\documentclass[11pt,onecolumn,english,preprintnumbers,amsmath,amssymb,floatfix,nofootinbib]{revtex4}
\usepackage{tikz,xcolor}
\usepackage[colorlinks = true,  
linkcolor = blue,
urlcolor  = blue,
citecolor = blue,
anchorcolor = blue]{hyperref}

\definecolor{lime}{HTML}{A6CE39}
\DeclareRobustCommand{\orcidicon}{%
	\begin{tikzpicture}
		\draw[lime, fill=lime] (0,0) 
		circle [radius=0.16] 
		node[white] {{\fontfamily{qag}\selectfont \tiny ID}};
		\draw[white, fill=white] (-0.0625,0.095) 
		circle [radius=0.007];
	\end{tikzpicture}
	\hspace{-2mm}
}

\foreach \x in {A, ..., Z}{%
	\expandafter\xdef\csname orcid\x\endcsname{\noexpand\href{https://orcid.org/\csname orcidauthor\x\endcsname}{\noexpand\orcidicon}}
}

\usepackage[T1]{fontenc}
\usepackage[latin9]{inputenc}
\usepackage{color}
\usepackage{array}
\usepackage{amstext}
\usepackage{graphicx}
\usepackage{esint}
\usepackage{rotating}
\usepackage{appendix}
\usepackage{float}
\usepackage{subcaption}
\usepackage{amsmath}

\usepackage[font=small,labelfont=bf]{caption}
\usepackage{hyperref}
\usepackage{xcolor}
\usepackage[normalem]{ulem}
\usepackage{placeins}
\usepackage{ragged2e}
\usepackage{cleveref}

 \usepackage{amsmath}
\usepackage{tikz}
 \usetikzlibrary{decorations.pathmorphing}

\makeatletter

\@ifundefined{textcolor}{}
{%
	\definecolor{BLACK}{gray}{0}
	\definecolor{WHITE}{gray}{1}
	\definecolor{RED}{rgb}{1,0,0}
	\definecolor{GREEN}{rgb}{0,1,0}
	\definecolor{BLUE}{rgb}{0,0,1}
	\definecolor{CYAN}{cmyk}{1,0,0,0}
	\definecolor{MAGENTA}{cmyk}{0,1,0,0}
	\definecolor{YELLOW}{cmyk}{0,0,1,0}
}

\@ifundefined{definecolor}
{\usepackage{color}}{}
\@ifundefined{definecolor}
{\usepackage{color}}{}
\makeatother
\usepackage{babel}

\newcommand{\beq}{\begin{equation}}
	\newcommand{\eeq}{\end{equation}}

\def\Re{{\cal R \mskip-4mu \lower.1ex \hbox{\it e}\,}}
\def\Im{{\cal I \mskip-5mu \lower.1ex \hbox{\it m}\,}}

\def\tev{\,{\ifmmode\mathrm {TeV}\else TeV\fi}}
\def\gev{\,{\ifmmode\mathrm {GeV}\else GeV\fi}}
\def\mev{\,{\ifmmode\mathrm {MeV}\else MeV\fi}}
\def\to{\rightarrow}
\begin{document}

	%%%%%%%%%%%%%%%%%%%%%%%%%%%%%%
	\title{ Non-Abelian Vector Dark Matter via an Axion Portal }

	\author{Fatemeh Afzalzadeh$^{1}$\orcidA{}}
	\email{fateme.afzalzadeh@ut.ac.ir}
	
	\author{Sepehr Hassanabadi$^{1}$\orcidB{}}
	\email{Sepehrhassanabadi.2000@gmail.com}
	
	\author{Sara Khatibi$^{1}$\orcidC{}}
	\email{sara.khatibi@ut.ac.ir}

	\affiliation {$^{(1)}$Department of Physics, University of Tehran, North Karegar Ave., Tehran 14395-547, Iran }

	%\date{\today}

	%%%%%%%%%%%%%%%%%%%%%%%%%%%%%  Abstract  %%%%%%%%%%%%%%%%%%
\begin{abstract}
We investigate a multi-component dark matter framework featuring a non-Abelian $SU(2)_R$ hidden sector that communicates with the Standard Model (SM) via an axion-like particle (ALP) portal. In this construction, the massive $SU(2)_R$ gauge bosons are mass-degenerate and serve as viable dark matter candidates. Because ALP interactions with SM fermion fields are loop-induced and suppressed by the symmetry-breaking scale $f_a$, the model naturally evades stringent direct detection limits. Assuming thermal equilibrium in the early universe, we evaluate dark matter production via the thermal freeze-out mechanism and demonstrate that the observed relic abundance can be successfully reproduced across a wide range of dark matter and ALP masses. Finally, we confront the viable parameter space with a comprehensive set of constraints from indirect detection, terrestrial collider searches, beam-dump experiments, and astrophysical cooling bounds, identifying promising near-resonant and unexcluded windows.
\end{abstract}
	%%%%%%%%%%%%%%%%%%%%%%%%%%%%%%%%%%%%%%%%%%%%%%%%%%%%%%

	%\pacs{12.39.-x, 14.65.Bt, 12.38.-t, 12.38.Bx}

	\maketitle

	%\tableofcontents{}

	\newpage
	%%%%%%%%%%%%%%%%%INTRODUCTION%%%%%%%%%%%%%%
	\section{Introduction} \label{intro}
	%%%%%%%%%%%%%%%%%%%%%%%%%%%%%%%%%%%%%%%%%%%
Despite overwhelming astrophysical and cosmological evidence for dark matter (DM), its fundamental particle nature and non-gravitational interactions with the Standard Model (SM) remain unknown. In a wide class of models, DM resides in a hidden sector that is neutral under the SM gauge group and communicates with the visible sector only through weak interactions mediated by a portal particle. While traditional portal frameworks rely on renormalizable operators--- such as the Higgs, vector (kinetic mixing), and neutrino portals--- strong constraints from direct detection searches have motivated alternative, higher-dimensional mediation mechanisms. In particular, pseudoscalar or axion-like particle (ALP) portals offer an attractive framework, because their interactions with SM matter are loop-induced and suppressed by the symmetry-breaking scale $f_a$, they naturally evade tight nuclear recoil limits while still allowing efficient thermal freeze-out in the early universe. 	

Many extensions of the SM predict new light pseudoscalar particles that help address several of its theoretical and observational shortcomings. The most prominent example is the quantum chromodynamics (QCD) axion, which arises as a pseudo-Nambu-Goldstone (pNG) boson from a spontaneously broken global $U(1)_{\text{PQ}}$ symmetry proposed by Peccei and Quinn to solve the strong $CP$ problem~\cite{Peccei:1977hh, Weinberg:1977ma, Wilczek:1977pj,tHooft:1976rip}. Whenever an approximate global $U(1)$ symmetry is spontaneously broken at a high energy scale $f_a$ much larger than the electroweak scale, it yields a light pNG boson known as an ALP. Unlike the QCD axion, whose mass and couplings are strictly linked, an ALP's mass $M_a$ and symmetry-breaking scale $f_a$ act as independent parameters, with its interactions to SM and dark sector fields suppressed by $1/f_a$. This decoupling makes ALPs exceptionally versatile mediators between the visible and hidden sectors.

The phenomenology of ALP portals has been extensively explored in the literature across a variety of dark sector realizations~\cite{Nomura:2008ru,Hochberg:2018rjs,Freytsis:2009ct,Bharucha:2022lty,Ghosh:2023tyz,Ge:2021cjz,Dror:2023fyd,DEramo:2025xef}. Most existing studies focus on fermionic DM scenarios in which the ALP couples simultaneously to dark fermions and SM matter fields~\cite{Gola:2021abm,Bharucha:2022lty,Armando:2023zwz,Bhattacharya:2025hme}, or mediates interactions primarily through couplings to SM gluons~\cite{Fitzpatrick:2023xks} and electroweak gauge bosons~\cite{Allen:2024ndv}. Beyond fermionic candidates, vector DM models originating from a simple Abelian $U(1)$ hidden gauge group coupled to an ALP portal have also been investigated~\cite{Kaneta:2016wvf,Kaneta:2017wfh,Ejlli:2016asd,Arias:2020tzl,Jodlowski:2024ayf}. On the other hand, while non-Abelian gauge symmetries in the dark sector have attracted considerable attention due to their rich dynamics and built-in stability mechanisms~\cite{Hambye:2008bq,Hambye:2009fg,Elahi:2019jeo,Elahi:2022hgj,Gross:2015cwa,Ghosh:2020ipy,Diaz-Cruz:2010czr,Choi:2019zeb,Bian:2014cja,Belyaev:2022shr,Baouche:2021wwa,Barman:2019lvm,Barman:2017yzr,Nomura:2020zlm}, such non-Abelian dark sectors have not yet been systematically studied in conjunction with an ALP portal. Exploring this interplay between a non-Abelian dark gauge group and an ALP mediator is therefore a primary motivation of the present work.

In this paper, we consider a non-Abelian $SU(2)_R$ hidden sector that communicates with the SM via an axion or ALP portal. Specifically, we examine scenarios in which the ALP couples to both the dark gauge bosons ($W_R^i$) and the SM electroweak gauge sector. Within this framework, the massive dark gauge bosons are degenerate in mass, naturally realizing a multi-component DM setup stabilized by the underlying symmetry. We show that this model reproduces the observed cosmological relic abundance through thermal freeze-out, while demonstrating how a wide range of indirect, collider, and astrophysical searches constrain the viable parameter space. 
Because ALP couplings to SM matter fields are loop-induced and suppressed by the scale $f_a$, direct detection rates remain well below current experimental limits; we provide an estimate of the scattering cross sections in Appendix~\ref{sec:AppA}.

  The rest of this paper is organized as follows. In Section~\ref{sec:model}, we outline the theoretical details of the model. Section~\ref{sec:Pro} is devoted to the early-universe production of DM and the calculation of its thermal relic abundance. In Section~\ref{sec:ID}, we investigate indirect detection constraints and examine how they bound the parameter space. Terrestrial collider bounds are discussed in Section~\ref{sec:coll}, followed by astrophysical constraints derived from Supernova (SN) 1987A in Section~\ref{sec:Astro}.
Finally, we summarize our main conclusions in Section~\ref{sec:summary}. An estimate of the direct detection cross sections is provided in Appendix~\ref{sec:AppA}, while analytical expressions for the thermally averaged DM annihilation cross sections and the partial decay widths of the ALP are collected in Appendix~\ref{sec:AppB}.

	%%%%%%%%%%%%%%% MODEL %%%%%%%%%%%%%%%%
	\section{Theoretical Framework}\label{sec:model}
	%%%%%%%%%%%%%%%%%%%%%%%%%%%%%%%%%%%%%%

In this section, we construct the theoretical framework of an axion-portal dark sector governed by a non-Abelian gauge symmetry, $SU(2)_R$. The particle content of the dark sector comprises three gauge fields, $W_R^a$ ($a=1,2,3$), and a complex scalar doublet $\phi$ charged under $SU(2)_R$, while all SM fields are singlet representations of this dark symmetry. The total Lagrangian of the model can be generally expressed as follows:
\begin{equation}\label{eq:lagtot}
\mathcal{L} = \mathcal{L}_{\text{SM}} + \mathcal{L}_{\text{ALP}} + \mathcal{L}_{\text{DS}} + \mathcal{L}_{\text{ALP-SM}} + \mathcal{L}_{\text{ALP-DM}},
\end{equation}
where the $\mathcal{L}_{\text{SM}}$ is the SM Lagrangian. The ALP Lagrangian is given by, 
\begin{align}\label{eq:lagALP}
  \mathcal{L}_{\text{ALP}} &= \frac{1}{2}(\partial_\mu a)(\partial^\mu a) - \frac{1}{2}M_a^2 a^2,
\end{align}
where $a$ is characterized by a mass $M_a$ and an effective decay constant $f_a$.
The dark sector Lagrangian is expressed as:
\begin{align}\label{eq:lagDS}
\mathcal{L}_{\text{DS}} &= -\frac{1}{4} W_{R\, \mu\nu}^{b} W_{R}^{b}{}^{\mu\nu} + (D_{\mu}\phi)^\dag (D^{\mu}\phi)-V(\phi,H),
\end{align}
where the covariant derivative is defined as $D_{\mu} = {\partial}_{\mu} - i g_{R} \frac{{\sigma}^b}{2} W_{R\, \mu}^{b}$, with $g_R$ being the $SU(2)_R$ gauge coupling. The field strength tensor is $W_{R\, \mu\nu}^b = \partial_{\mu}W_{R\, \nu}^b - \partial_{\nu}W_{R\, \mu}^b + g_{R} \epsilon^{bcd}W_{R\, \mu}^c W_{R\, \nu}^d$, and its dual is $\tilde{W}_{R}{}^{\mu\nu\,b} \equiv \frac{1}{2} \epsilon^{\mu\nu\rho\sigma} W_{R}{}_{\rho\sigma}^b$.

Following spontaneous symmetry breaking (SSB) in both the SM and the dark sector, the scalar fields $H$ and $\phi$ acquire non-zero vacuum expectation values (VEV), $v_H$ and $v_\phi$, governed by the tree-level scalar potential:
\begin{equation}\label{eq:scalar_potential}
V(\phi, H) = -\mu_H^2 H^\dagger H - \mu_\phi^2 \phi^\dagger \phi + \lambda_H (H^\dagger H)^2 + \lambda_\phi (\phi^\dagger \phi)^2 + \varepsilon (H^\dagger H)(\phi^\dagger \phi).
\end{equation}
The quartic portal term $\varepsilon (H^\dagger H)(\phi^\dagger \phi)$ induces mixing between the dark scalar and the SM Higgs boson, which can in principle serve as an alternative scalar portal between the two sectors. However, because our focus in this work rests exclusively on the axion portal, we work in the hierarchical regime where $v_\phi \gg v_H$. In this limit, the resulting mixing angle, defined by mass-matrix diagonalization as
\begin{equation}\label{eq:mixing_angle}
\alpha = \frac{1}{2} \tan^{-1}\left( \frac{\varepsilon v_\phi v_H}{\lambda_H v_H^2 - \lambda_\phi v_\phi^2} \right),
\end{equation}
becomes naturally small, effectively decoupling the scalar portal.

The SSB induced by the scalar doublet imparts an identical mass across the entire vector triplet, $M_{W_R} = \frac{1}{2} g_R v_\phi$. Furthermore, the stability of these DM candidates is guaranteed by a combination of the particle mass spectrum and a residual discrete symmetry. Specifically, the dark sector Lagrangian respects a $\mathbb{Z}_2$ parity under which the charged dark gauge bosons transform as $W_R^\pm \to -W_R^\pm$, while the neutral component ($W_R^3$), the ALP, the dark scalar, and all SM fields remain $\mathbb{Z}_2$-even.
This parity prevents the single decay of the charged states. At the same time, because all three gauge bosons are degenerate in mass, kinematic decay channels among them are strictly forbidden, rendering the neutral component $W_R^3$ equally stable and establishing all three vector states as viable, multi-component DM candidates.

The dark sector communicates with the SM exclusively via a pNG portal mediated by the ALP. The interaction between the ALP and the electroweak gauge fields of the SM is described by:
\begin{align}
  \mathcal{L}_{\text{ALP-SM}} &= -\frac{1}{4} \frac{C_{B}}{f_{a}} a B_{\mu\nu} \tilde{B}^{\mu\nu} -\frac{1}{4} \frac{C_{W}}{f_{a}} a W_{\mu\nu}^b \tilde{W}^{b\mu\nu},
\end{align}
where $B$ and $W^b$ are the gauge fields corresponding to $U(1)_{Y}$ and $SU(2)_{L}$, respectively.\footnote{There are additional mass-dimension 5 operators, such as gluon-ALP couplings or radiatively induced couplings to SM fermions, but for simplicity we focus exclusively on the electroweak ALP couplings throughout this study (except in Appendix~\ref{sec:AppA}).} Note that these interactions are suppressed by the ALP decay constant $f_a$, whose scale is related to new physics via $\Lambda \sim 4\pi f_{a}$~\cite{Bauer:2021mvw}.

After electroweak symmetry breaking (EWSB), these effective interactions are mapped onto physical mass eigenstates---the photon ($\gamma$), the $Z$ boson, and the $W^\pm$ gauge bosons---rewriting the Lagrangian as:
\begin{equation}\label{eq:lagALPSM}
\mathcal{L}_{\text{ALP-SM}} = -\frac{g_{a\gamma\gamma}}{4} a F_{\mu\nu} \tilde{F}^{\mu\nu} -\frac{g_{aZZ}}{4} a Z_{\mu\nu} \tilde{Z}^{\mu\nu} -\frac{g_{a\gamma Z}}{2} a F_{\mu\nu} \tilde{Z}^{\mu\nu} -\frac{g_{aWW}}{2} a W_{\mu\nu}^{+} \tilde{W}^{-\mu\nu},
\end{equation}
where the physical couplings are expressed in terms of $C_B$, $C_W$, $f_a$, and the Weinberg angle $\theta_W$ as:
\begin{equation}\label{eq:coff}
\begin{split}
   g_{a\gamma\gamma} &= \frac{1}{f_{a}} (C_{B} \cos^2\theta_{W} + C_{W} \sin^2\theta_{W}), \\
   g_{aZZ} &= \frac{1}{f_{a}} (C_{B} \sin^2\theta_{W} + C_{W} \cos^2\theta_{W}), \\
   g_{a\gamma Z} &= \frac{1}{f_{a}} (C_{W} - C_{B}) \sin\theta_{W} \cos\theta_{W},\\
   g_{aWW} &= \frac{C_{W}}{f_{a}}.
\end{split}
\end{equation}

Finally, the interaction between the ALP and the dark gauge fields is introduced via the anomaly operator:
\begin{align}\label{eq:lagALPDM}
  \mathcal{L}_{\text{ALP-DM}} &= -\frac{g_{aW_{R}W_{R}}}{4} a W_{R\,\mu\nu}^{b} \tilde{W}_{R}^{b}{}^{\mu\nu},
\end{align}
where we define the effective dark coupling constant as $g_{aW_{R}W_{R}} \equiv \frac{8 C_{W_R}}{f_a}$.

The following set of independent free parameters characterizes the model:
\begin{equation}\label{eq:free_parameters}
  M_a, \, f_a, \, M_{W_R}, \, C_B, \, C_W, \, C_{W_R}.
\end{equation}

As noted earlier, to suppress the Higgs portal and keep the focus on the ALP portal, we take a large dark VEV such as $v_\phi \sim 10^5\,\text{GeV}$ with small portal mixing $\epsilon$. Through $M_{W_R} = \frac{1}{2} g_R v_\phi$, scanning $M_{W_R}$ from $10^{-1}\,\text{GeV}$ to $10^4\,\text{GeV}$ for $v_\phi \sim 10^5\,\text{GeV}$ corresponds to a small dark gauge coupling in the range $g_R \sim 10^{-6}\text{--}10^{-1}$. 
For the electroweak sector, we focus on two standard benchmark choices:
\begin{itemize}
    \item[(i)] \textbf{$B$-dominance:} $C_B = 1$ and $C_W = 0$,
    \item[(ii)] \textbf{$W$-dominance:} $C_W = 1$ and $C_B = 0$.
\end{itemize}
Furthermore, for simplicity, we fix the dark sector coefficient to $C_{W_R} = 1$ throughout our study. Armed with these interaction terms and benchmark configurations, we proceed in the next section to investigate the DM production mechanism in the early Universe.

%%%%%%%%%%%%%%% PRODUCTION %%%%%%%%%%%%%%%%
\section{Dark Matter Production and Thermal Relic Abundance}\label{sec:Pro}
%%%%%%%%%%%%%%%%%%%%%%%%%%%%%%%%%%%%%%

In this section, we investigate the cosmological evolution and the DM production mechanisms in the early Universe. Specifically, we focus on the standard thermal freeze-out scenario~\cite{Kolb:1990vq,Steigman:2012nb}, wherein both the $SU(2)_R$ vector triplet DM candidates ($W_R^i$) and the mediating ALP maintain equilibrium with the SM thermal bath at high temperatures via their respective portal interactions. Non-thermal production scenarios, such as freeze-in mechanism
~\cite{Hall:2009bx,Elahi:2014fsa}, are beyond the scope of this study and are left for future investigation.

\begin{figure}[ht]
	\begin{center}
		\includegraphics[width=0.3\textwidth]{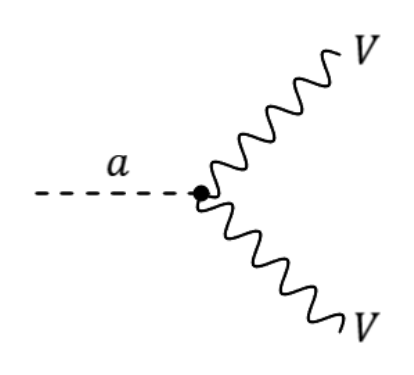}     
		\hspace{1cm}
		\includegraphics[width=0.31\textwidth]{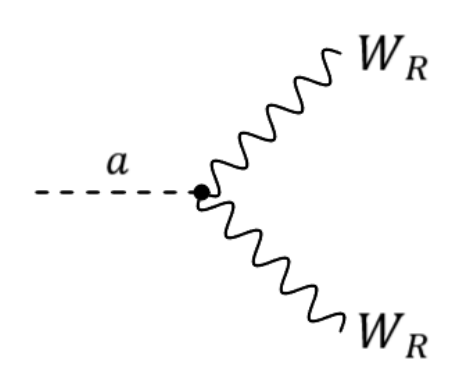}
\caption{\justifying Interaction vertices governing the axion-portal couplings. \textbf{Left:} Coupling between the ALP and a pair of SM electroweak gauge bosons, where $VV \in \{\gamma\gamma, \gamma Z, ZZ, W^+W^-\}$. \textbf{Right:} Coupling between the ALP and a pair of dark vector bosons, covering the component combinations $W_R^\pm W_R^\mp$ and $W_R^3 W_R^3$.}
		\label{fig:Vertices}
	\end{center}
\end{figure}

\begin{figure}
	\begin{center}
        \includegraphics[width=0.4\textwidth]{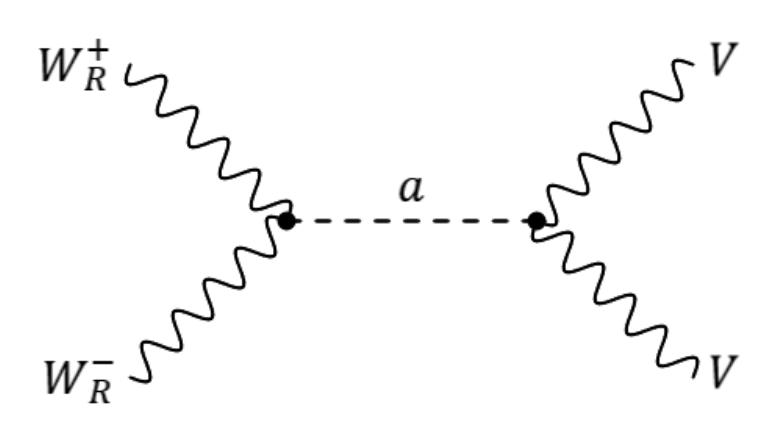}\\
        \includegraphics[width=0.3\textwidth]{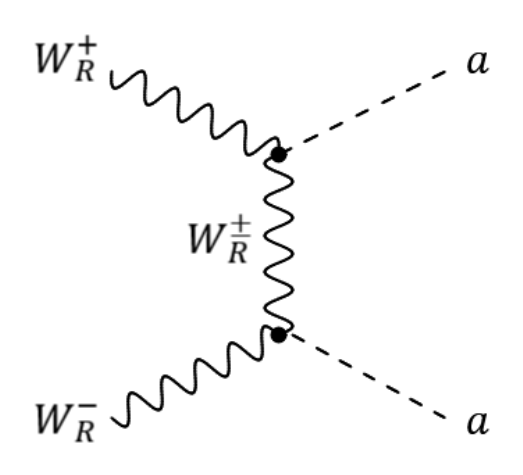}
        \includegraphics[width=0.3\textwidth]{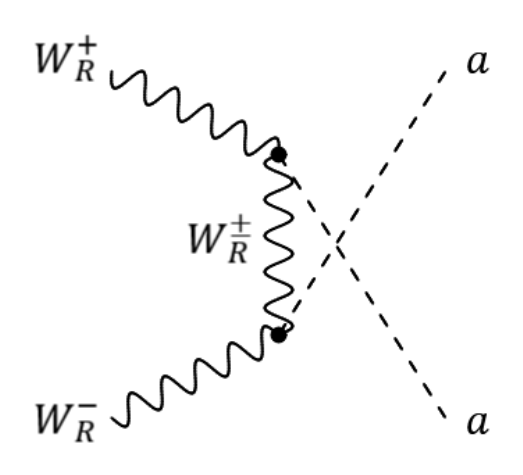}
\caption{\justifying Feynman diagrams for DM annihilation channels. \textbf{Top:} Annihilation into a pair of SM gauge bosons via an $s$-channel ALP mediator. \textbf{Bottom:} Annihilation into a pair of ALPs via $t$-channel (left) and $u$-channel (right) exchange processes.\label{fig:Annihilation_Diagrams}}
		\label{fig:channel}
	\end{center}
\end{figure}

Based on the ALP-SM and ALP-DM interaction terms (Eqs.~\ref{eq:lagALPSM} and \ref{eq:lagALPDM}), the primary vertices governing the thermal freeze-out dynamics are illustrated in Fig.~\ref{fig:Vertices}. Through these interactions, the dark vector bosons ($W_R^i$) maintain thermal contact with the SM bath primarily via ALP-mediated annihilation processes, which dictate the final relic abundance:
\footnote{In addition to these leading channels, other symmetry-permitted processes, such as semi-annihilations ($W_R W_R \to a W_R$) and elastic dark-sector scatterings ($W_R W_R \to W_R W_R$), yield subdominant contributions to the total thermally averaged cross-section due to small dark gauge coupling ($g_{R}$), and are consequently omitted from the primary calculation.}
\begin{itemize}
    \item \textbf{$W_R W_R \to a a$:} When $M_a \leq M_{W_R}$, the kinematic threshold is satisfied, and the annihilation of DM into a pair of ALPs becomes the dominant channel.
    \item \textbf{$W_R W_R \to V V$:} For $M_a > M_{W_R}$, the ALP pair-production channel is kinematically closed, and annihilation proceeds through an $s$-channel diagram into a pair of SM gauge bosons ($VV \in \{\gamma\gamma, \gamma Z, ZZ, W^+W^-\}$). Near the resonance condition $M_a \approx 2M_{W_R}$, the cross-section experiences a pronounced enhancement as the ALP mediator goes on-shell, whereas far from resonance, the process is mediated by an off-shell ALP.
\end{itemize}
Feynman diagrams corresponding to above annihilation processes are illustrated in Fig.~\ref{fig:channel}.
The thermal dynamics in this regime are also heavily influenced by the decay modes of the ALP mediator:
\begin{itemize}
    \item \textbf{$a \to W_R W_R$:} If $M_a > 2M_{W_R}$, the ALP decay channel into DM is kinematically open, providing an important thermal link between the dark sector and the SM bath.
    \item \textbf{$a \to V V$:} If $M_a < 2M_{W_R}$, decays into DM are forbidden, and decays into SM gauge boson pairs dominate. In particular, for $M_a < M_Z$, the exclusively open decay mode into gauge bosons is restricted to the diphoton channel ($\gamma\gamma$).
\end{itemize}

To compute the DM relic abundance within the standard thermal freeze-out framework, we adopt Maxwell-Boltzmann statistics, which provide an excellent approximation for non-relativistic species. Because the dark sector contains an $SU(2)_R$ vector triplet ($W_R^i$ with $i = 1, 2, 3$), all three components are mass-degenerate and possess identical gauge and portal interactions. Consequently, the evolution of the comoving yield $Y_{W_R} \equiv n_{W_R}/s$ for each individual component is governed by the Boltzmann equation (see Appendix \ref{sec:AppB} for a detailed derivation):
\begin{align}\label{50}
\frac{dY_{W_R}}{dx} &= -\frac{s \langle \sigma_{W_R W_R \to VV} v \rangle^{\text{sub}} (Y_{W_R}^{\text{eq}})^2}{x H(x)} \left[ \frac{Y_{W_R}^2}{(Y_{W_R}^{\text{eq}})^2} - 1 \right] \notag \\
&\quad - \frac{s \langle \sigma_{W_R W_R \to aa} v \rangle (Y_{W_R}^{\text{eq}})^2}{x H(x)} \left[ \frac{Y_{W_R}^2}{(Y_{W_R}^{\text{eq}})^2} - 1 \right] \notag \\
&\quad - \frac{\langle \Gamma_a \rangle Y_a^{\text{eq}}}{x H(x)} \text{Br}(a \to W_R W_R) \left[ \frac{Y_{W_R}^2}{(Y_{W_R}^{\text{eq}})^2} - 1 \right],
\end{align}
where $x \equiv M_{W_R}/T$ is the dimensionless inverse-temperature parameter, $s$ is the entropy density, $H(x)$ is the Hubble expansion rate, and $Y_{W_R}^{\text{eq}}$ (along with $Y_a^{\text{eq}}$) denotes the equilibrium comoving number density.

In Eq.~\ref{50}, $\langle \sigma_{W_R W_R \to VV} v \rangle^{\text{sub}}$ represents the thermally averaged annihilation cross-section into SM gauge bosons evaluated within a subtraction scheme. This subtraction is essential to avoid double-counting contributions that occur when on-shell ALP production and subsequent decay channels are open, and is explicitly defined as:
\begin{align}
  \langle \sigma_{W_R W_R \to VV} v \rangle^{\text{sub}} = \langle \sigma_{W_R W_R \to VV} v \rangle - \frac{Y_{a}^{\text{eq}}}{s (Y_{W_R}^{\text{eq}})^2} \langle \Gamma_a \rangle \text{Br}(a \to W_R W_R)\text{Br}(a \to VV),
\end{align}
where $\text{Br}(a \to W_R W_R)$ and $\text{Br}(a \to VV)$ denote the branching fractions of the ALP into dark gauge bosons and SM electroweak gauge boson pairs, respectively, and $\langle \Gamma_a \rangle$ is the thermally averaged ALP decay width.
A comprehensive discussion and explicit analytical expressions for the individual decay rates, tree-level cross-sections, and thermally averaged quantities are provided in Appendix \ref{sec:AppB}.

\begin{figure}
	\begin{center}
\begin{subfigure}[b]{0.48\textwidth}
\begin{center}
        \includegraphics[width=1\textwidth]{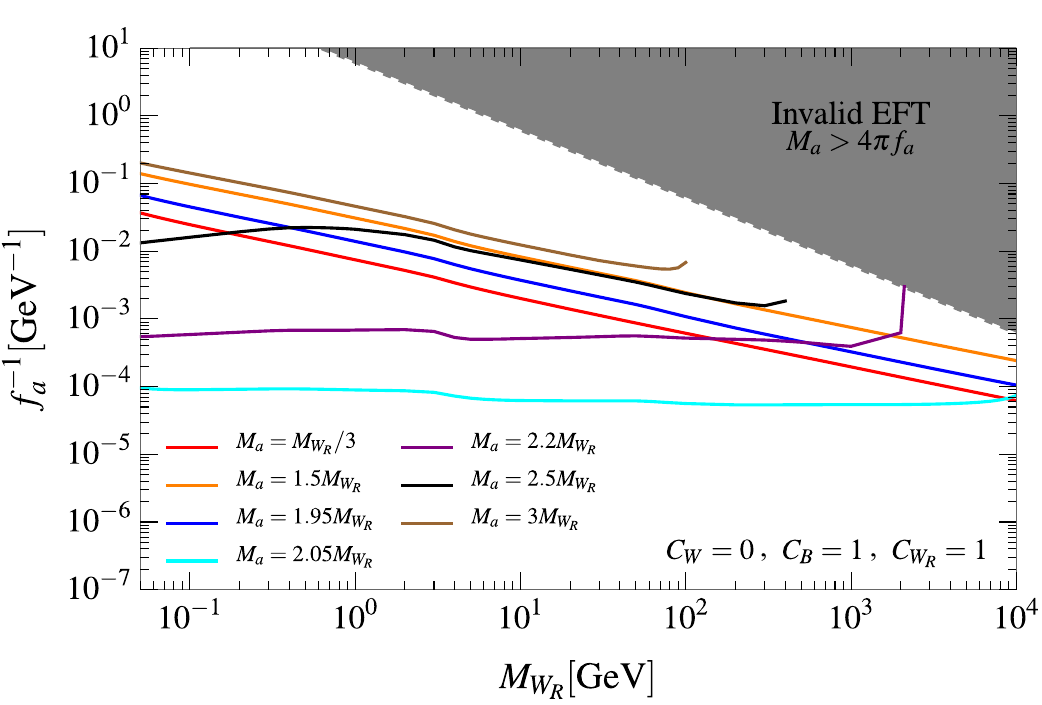}
\end{center}
\end{subfigure}
\hfill
\begin{subfigure}[b]{0.48\textwidth}
\begin{center}
        \includegraphics[width=1\textwidth]{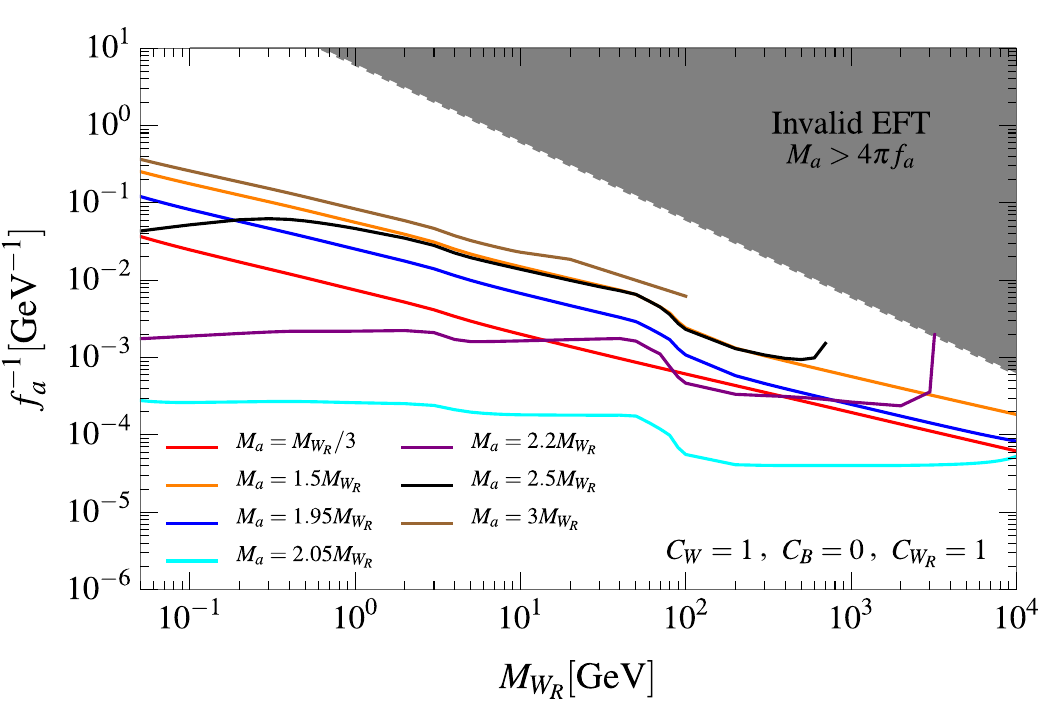}
\end{center}
\end{subfigure}
\caption{\justifying dark matter relic abundance contours in the $(M_{W_R}, f_a)$ parameter plane for various mass ratios ($M_a/M_{W_R}$). \textbf{Left:} Hypercharge-coupled benchmark ($B$-dominance). \textbf{Right:} $SU(2)_L$-coupled benchmark ($W$-dominance).\label{Fig3}}
		\label{fig:relic}
	\end{center}
\end{figure}

To map the parameter space that yields the observed DM relic density, we implement our model 
within the \textbf{FeynRules} package~\cite{Alloul:2013bka}, which automatically derives the analytical 
Feynman rules and generates the necessary model files. The \textbf{CalcHEP} output format~\cite{Belyaev:2012qa} 
is subsequently interfaced with \textbf{micrOMEGAs~6.2.3}~\cite{Alguero:2023zol} to numerically solve the Boltzmann equation.
This procedure allows us to systematically scan the parameter space and isolate the viable regions compatible with the observed DM relic abundance, $\Omega h^2 \approx 0.12$~\cite{Planck:2018vyg}.
The resulting contours of the DM relic abundance, computed via \textbf{micrOMEGAs} across the $(M_{W_R}, f_a)$ parameter space, are illustrated in Fig.~\ref{fig:relic} for various mass ratios ($M_a/M_{W_R}$) within our considered electroweak benchmark scenarios.

As illustrated in the figure, in the regime where $M_a \leq M_{W_R}$, DM annihilation into a pair of ALPs dominates the freeze-out dynamics. From the analytical expressions derived in Appendix \ref{B.1}, the corresponding thermally averaged cross-section scales as $\langle \sigma v \rangle \sim M_{W_R}^2 / f_a^4$. Maintaining the observed relic abundance therefore requires a parametric scaling of $1/f_a \sim M_{W_R}^{-1/2}$, which is clearly reflected in the logarithmic contours of Fig.~\ref{fig:relic} for the red ($M_a = M_{W_R}/3$) curve.
%Comparing the two benchmarks, a stronger effective coupling (i.e., a smaller decay constant $f_a$) is required when $M_a = M_{W_R}$ relative to the $M_a = M_{W_R}/3$ case, as the reduction in available phase space suppresses the annihilation cross-section and necessitates a larger interaction strength to achieve the correct thermal freeze-out.

In the regime where $M_a > M_{W_R}$, except just above the resonance, DM annihilates into SM states predominantly via an off-shell ALP mediator, yielding a qualitative behavior similar to the $M_a \leq M_{W_R}$ case. Comparing the orange ($M_a = 1.5 M_{W_R}$) and blue ($M_a = 1.95 M_{W_R}$) benchmarks, the annihilation cross section experiences a pronounced near-resonance enhancement for $M_a = 1.95 M_{W_R}$, necessitating a smaller effective coupling (larger $f_a$) to reproduce the observed relic density. Conversely, far above resonance, the cross section is heavily suppressed. As demonstrated by the black ($M_a = 2.5 M_{W_R}$) and brown ($M_a = 3 M_{W_R}$) contours, larger mass ratios result in an increasingly suppressed cross section, thereby requiring a stronger coupling. Note that these curves terminate where \textbf{micrOMEGAs} encounters numerical convergence limitations in extreme parameter regimes.

Comparing the $M_a = 2.5 M_{W_R}$ and $M_a = 1.5 M_{W_R}$ curves at lower masses, a distinct slope divergence appears due to the kinematic opening of the ALP decay channel into DM ($a \to W_R W_R$). In this domain, the $M_a^2 \Gamma_a^2$ term dominates the denominator of the cross section (see Appendix \ref{B.2}). However, when comparing $M_a = 2.5 M_{W_R}$ and $M_a = 3 M_{W_R}$, where the $a \to W_R W_R$ channel is open in both cases, the off-shell kinematic term $(4M_{W_R}^2 - M_a^2)^2$ (see Appendix \ref{B.2}) becomes the dominant factor in the denominator. Because this term is significantly larger for $M_a = 3 M_{W_R}$, the cross section is further suppressed, demanding a stronger coupling across the entire mass range.

In the narrow window near and just above resonance where ALP decay into DM dominates, the thermally averaged cross section scales as $\langle \sigma v \rangle \propto 1/f_a^2$ (see Appendix \ref{B.2}). Because the required relic abundance fixes $\langle \sigma v \rangle$ to a constant value, the effective coupling $f_a$ exhibits a nearly flat behavior with respect to $M_{W_R}$, forming the horizontal plateaus visible for the cyan ($M_a = 2.05 M_{W_R}$) and purple ($M_a = 2.2 M_{W_R}$) curves in Fig.~\ref{fig:relic}. As expected, the cyan contour lies at larger $f_a$ values due to its closer proximity to the resonance peak.

Finally, we highlight two prominent features visible in the contours. First, a visible inflection in the mass range from 1 to 10 GeV arises from the rapid variation of the effective relativistic degrees of freedom ($g_*$) during the QCD phase transition in the early Universe~\cite{Baumann:2022mni, Bauer:2017qwy}. Second, for the $W$-dominance benchmark, a distinct feature appears around $M_{W_R} \sim 100$ GeV, corresponding to the kinematic thresholds where physical $W$ and $Z$ gauge boson final states open up, modifying the effective annihilation rate and shifting the required coupling configuration to match the observed DM abundance.

%%%%%%%%%%%%%%% INDIRECT DETECTION %%%%%%%%%%%%%%%%
\section{Indirect Detection Constraints}\label{sec:ID}
%%%%%%%%%%%%%%%%%%%%%%%%%%%%%%%%%%%%%%%%%%%%%%%%%%%

Having established the thermal relic abundance in the previous section, we now examine experimental constraints from DM 
indirect detection. Given the null results from astrophysical searches to date, gamma-ray observations provide some of the 
most stringent probes of the model's parameter space, as high-energy photons propagate undeflected by galactic magnetic fields 
and experience negligible attenuation over galactic distances~\cite{Bauer:2017qwy, Slatyer:2017sev}. In our framework, 
DM annihilation generates observable gamma-ray signatures through two primary topologies: direct annihilation into 
diphotons ($W_R W_R \to \gamma \gamma$), which yields a sharp monochromatic photon line at $E_\gamma \simeq M_{W_R}$, 
and cascade annihilations ($W_R W_R \to aa$ followed by $a \to \gamma\gamma$), which produce a characteristic box-shaped 
photon spectrum.\footnote{In addition to these primary diphoton modes, broad continuum gamma-ray spectra are generated 
via annihilations into electroweak gauge boson final states ($W^+W^-$, $ZZ$, and $Z\gamma$), followed by subsequent 
hadronic/leptonic decays, final-state radiation (FSR), and internal bremsstrahlung~\cite{Slatyer:2017sev}.}

We begin our analysis by examining monochromatic photon line searches from Fermi-LAT~\cite{Foster:2022nva,Albert:2014hwa}, EGRET~\cite{Boddy:2015efa,Pullen:2006sy}, MAGIC~\cite{MAGIC:2022acl}, and H.E.S.S.~\cite{HESS:2018cbt}, applying their upper limits to the thermally averaged annihilation cross section $\langle \sigma_{{}_{W_R W_R \to \gamma\gamma}} v \rangle$. Because dedicated line searches can probe cross sections well below the canonical thermal freeze-out benchmark, $\langle \sigma v \rangle \approx 3 \times 10^{-26}\,\text{cm}^3/\text{s}$, indirect detection constraints remain highly relevant even in parameter regions where direct diphoton annihilation is a subdominant channel.

The Fermi Large Area Telescope (Fermi-LAT)~\cite{Fermi-LAT:2009ihh,Fermi-LAT:2012fsm} is a space-based observatory sensitive to gamma rays from roughly $20\text{ MeV}$ up to about $1\text{ TeV}$. Owing to its high angular and energy resolution, Fermi-LAT observations of the Galactic Center region place some of the most stringent limits on DM annihilation in the sub-TeV mass regime~\cite{Foster:2022nva}. Complementing these bounds at lower masses, the Energetic Gamma Ray Experiment Telescope (EGRET)~\cite{Thompson:1993zz} provides important historical constraints in the sub-10 GeV regime (from $100\text{ MeV}$ to $10\text{ GeV}$). To account for astrophysical uncertainties in the DM halo density profile and galactic diffuse background modeling, we incorporate both conservative~\cite{Boddy:2015efa} and optimistic~\cite{Pullen:2006sy} EGRET limits, thereby bracketing the observational uncertainty on the annihilation cross section.

In contrast, ground-based Imaging Atmospheric Cherenkov Telescopes (IACTs), such as the High Energy Stereoscopic System (H.E.S.S.)~\cite{HESS:2006fka} and the Major Atmospheric Gamma-ray Imaging Cherenkov (MAGIC)~\cite{Aleksic:2014poa,MAGIC:2014zas}  telescopes, probe significantly higher photon energies. Benefiting from their large effective collection areas, these facilities set the leading limits for DM masses from the multi-hundred GeV scale up to tens of TeV, dominating over space-based observatories in the heavy mass regime. Specifically, H.E.S.S. achieves peak sensitivity to monochromatic lines up to tens of TeV through observations of the Galactic Center halo, while MAGIC provides complementary high-energy constraints from Galactic Center observations~\cite{Slatyer:2017sev,HESS:2018cbt,MAGIC:2022acl}. Together, these space- and ground-based observatories provide continuous coverage across the full DM mass spectrum considered in our analysis.

Gamma-ray telescopes measure the differential photon flux arriving at Earth from regions of high DM density, such as the Galactic Center. For DM annihilation, this differential flux is given by~\cite{Slatyer:2017sev}
\begin{equation}\label{70}
  \frac{d\Phi_{\gamma}}{dE_{\gamma}} = \frac{\langle \sigma v \rangle}{8 \pi M_{W_R}^2}\frac{dN_{\gamma}}{dE_{\gamma}} J ,
\end{equation}
where $\langle \sigma v \rangle$ is the thermally averaged annihilation cross section (appropriately averaged over the degenerate $SU(2)_R$ triplet components), and $dN_{\gamma}/dE_{\gamma}$ denotes the differential photon energy spectrum produced per annihilation. In particular, for direct monochromatic annihilation into two photons ($W_R W_R \to \gamma\gamma$), this spectrum takes the form $dN_{\gamma}/dE_{\gamma} = 2\,\delta(E_{\gamma} - M_{W_R})$.

The astrophysical $J$-factor quantifies the integrated DM density squared along the line of sight (l.o.s.) within a given solid angle $\Delta\Omega$~\cite{Gaskins:2016cha,Slatyer:2017sev}:
\begin{equation}\label{71}
  J = \int_{\Delta\Omega} d\Omega \int_{\text{l.o.s.}} dl \, \rho_{\text{DM}}^2(l) ,
\end{equation}
where $\rho_{\text{DM}}$ is the DM halo mass density profile. Because predicted gamma-ray fluxes can vary by orders of magnitude depending on the assumed inner slope of the galactic halo, we adopt the standard Navarro-Frenk-White (NFW) profile~\cite{Navarro:1996gj, Navarro:1995iw} to evaluate the $J$-factor and derive the resulting observational upper bounds on $\langle \sigma v \rangle$.

In addition to galactic gamma-ray line searches, we incorporate constraints derived from observations of the Cosmic Microwave Background (CMB)~\cite{Slatyer:2015jla}. DM annihilation during and immediately following the recombination epoch ($z \sim 600$ to $1100$) injects energetic photons and charged particles into the intergalactic medium, ionizing and heating the gas and thereby modifying the cosmic ionization history. These modifications leave a characteristic imprint on the CMB temperature and polarization anisotropy power spectra. Unlike galactic gamma-ray searches, CMB observations constrain the total electromagnetic energy deposition summed over all open annihilation channels (including direct diphoton, electroweak gauge boson, and ALP cascade final states) and are largely free of local astrophysical uncertainties, such as galactic halo density profile variations and $J$-factor estimations~\cite{Bauer:2017qwy, Planck:2018vyg}. Consequently, Planck CMB measurements provide a robust, independent upper bound on the annihilation cross section $\langle \sigma v \rangle$ across a wide range of DM masses.

\begin{figure}[ht]
\begin{center}
\begin{subfigure}[b]{0.48\textwidth}
\begin{center}
        \includegraphics[width=1\textwidth]{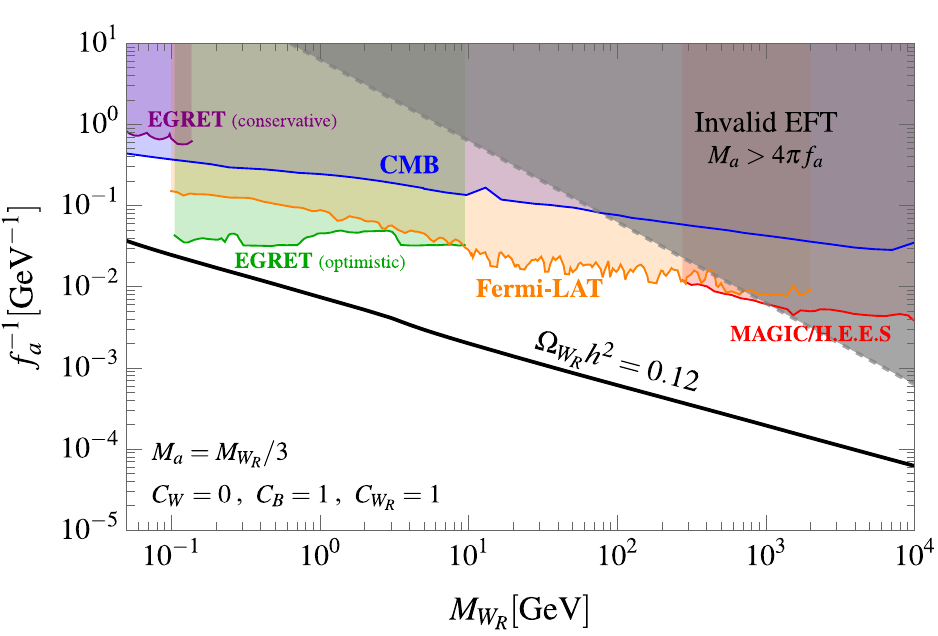}
\end{center}
\end{subfigure}
\hfill
\begin{subfigure}[b]{0.48\textwidth}
\begin{center}
        \includegraphics[width=1\textwidth]{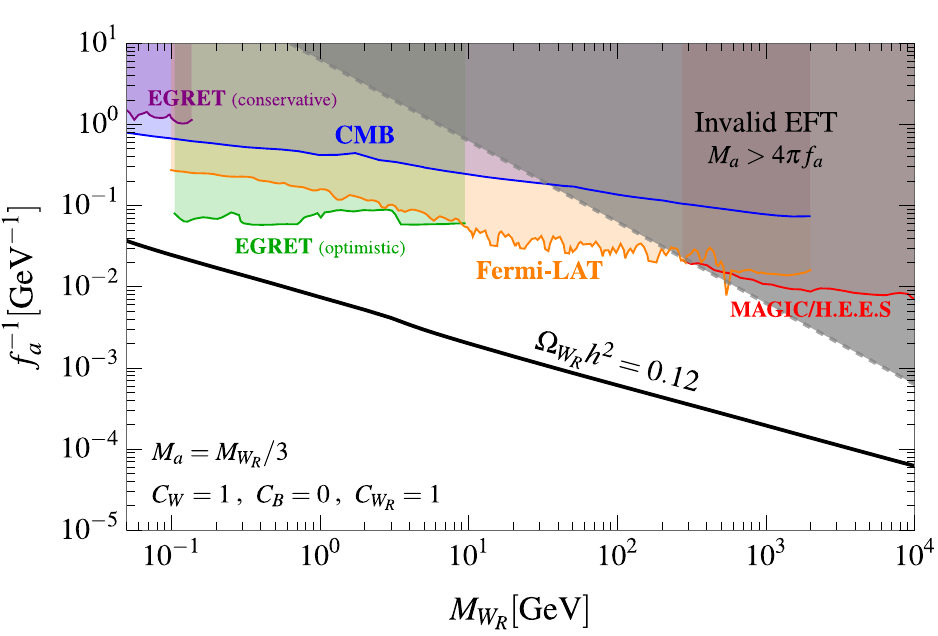}\\
\end{center}
\end{subfigure}
\begin{subfigure}[b]{0.48\textwidth}
\begin{center}
        \includegraphics[width=1\textwidth]{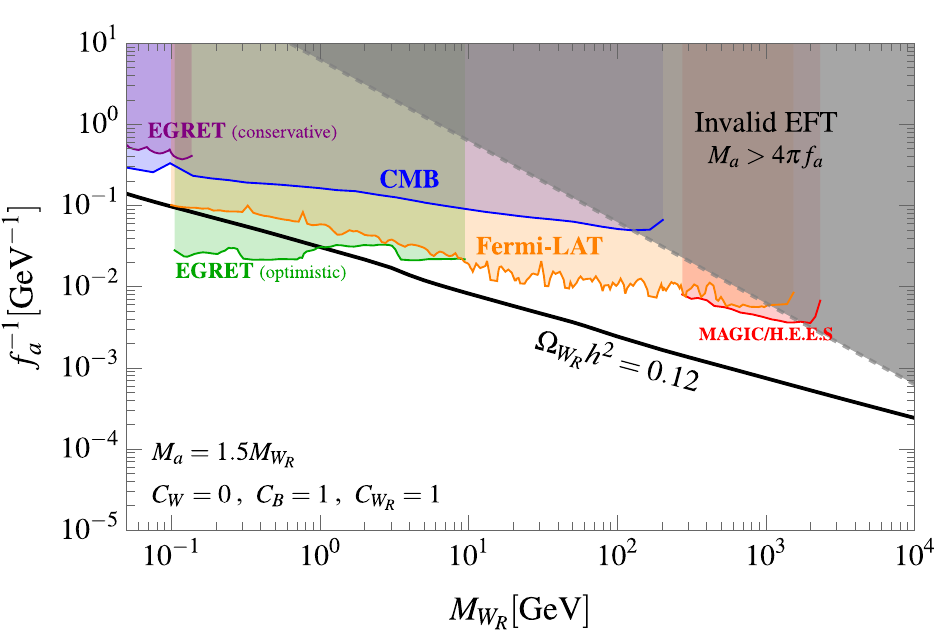}
\end{center}
\end{subfigure}
\hfill
\begin{subfigure}[b]{0.48\textwidth}
\begin{center}
        \includegraphics[width=1\textwidth]{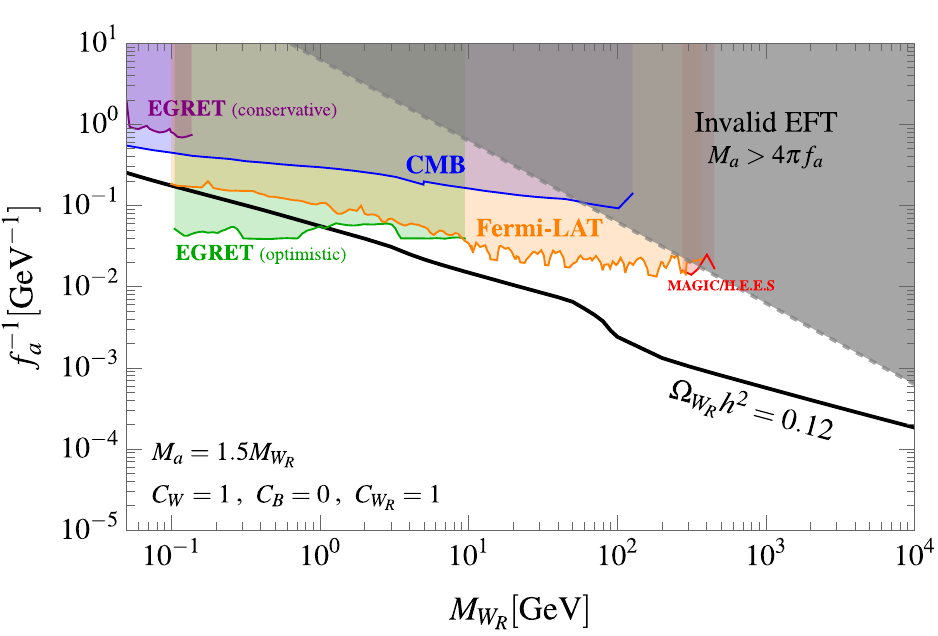}\\
\end{center}
\end{subfigure}
\begin{subfigure}[b]{0.48\textwidth}
\begin{center}
        \includegraphics[width=1\textwidth]{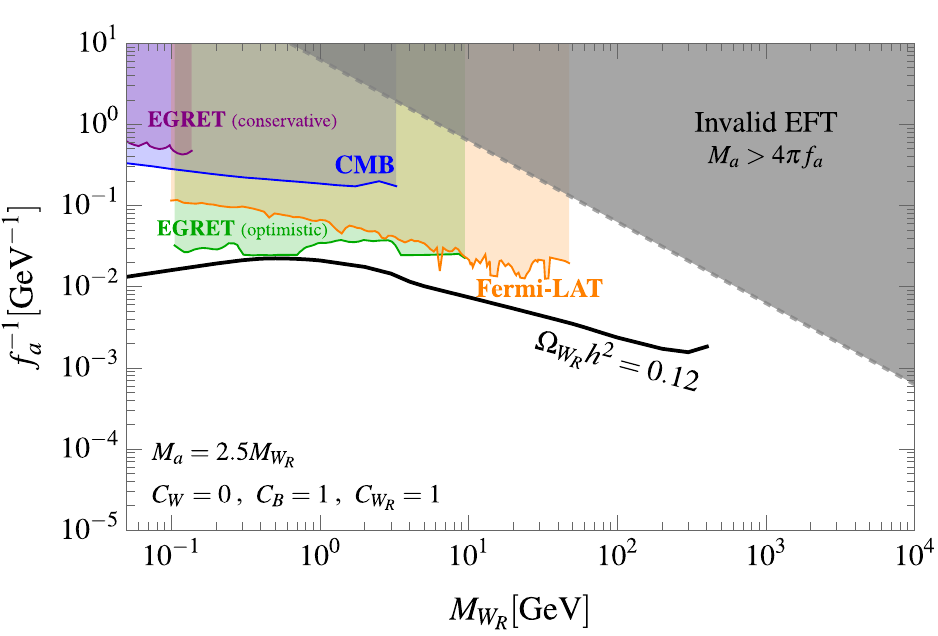}
\end{center}
\end{subfigure}
\hfill
\begin{subfigure}[b]{0.48\textwidth}
\begin{center}
        \includegraphics[width=1\textwidth]{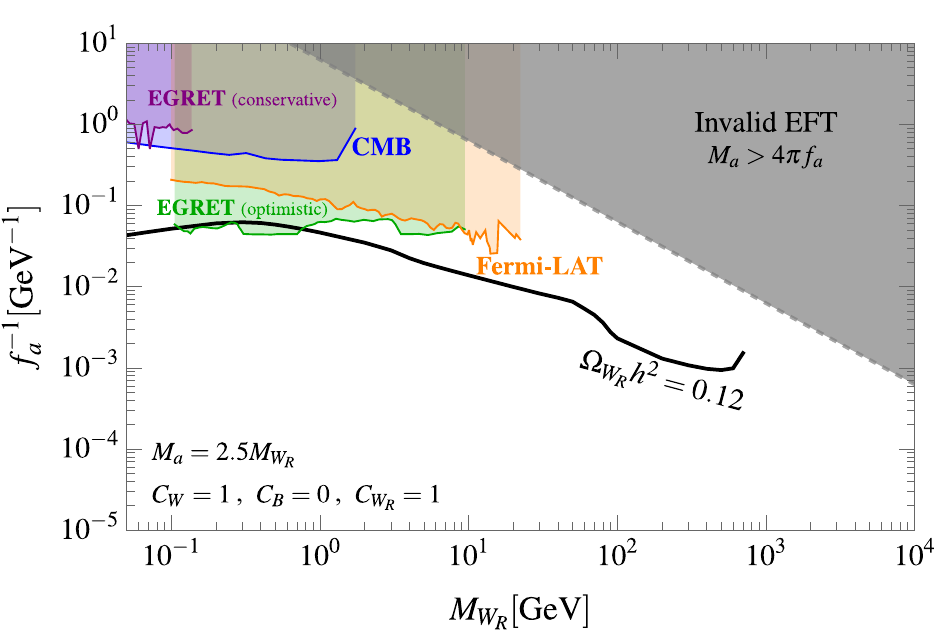}\\
\end{center}
\end{subfigure}
		\caption{\justifying Indirect detection constraints overlaid onto the $(M_{W_R}, 1/f_a)$ parameter space alongside the observed thermal relic abundance contours ($\Omega h^2 \approx 0.12$) across different mass regimes far from resonance. The left and right columns display results for the hypercharge-coupled ($B$-dominance) and $SU(2)_L$-coupled ($W$-dominance) benchmarks, respectively. The rows correspond to representative ALP-to-DM mass ratios: 
\textbf{(top)} $M_a = M_{W_R} / 3$ ($M_a < M_{W_R}$, below resonance), 
\textbf{(middle)} $M_a = 1.5\, M_{W_R}$ ($M_a > M_{W_R}$, below resonance), and 
\textbf{(bottom)} $M_a = 2.5\, M_{W_R}$ ($M_a > M_{W_R}$, above resonance). 
The colored contours and shaded regions represent upper bounds from Planck CMB observations (blue), Fermi-LAT (orange), EGRET (green and purple), and MAGIC/H.E.S.S. (red), while the gray shaded region indicates where the effective field theory (EFT) description breaks down. Note that for $M_a = 2.5\, M_{W_R}$, the constraints from MAGIC and H.E.S.S. lie entirely within the non-valid EFT regime and are therefore omitted.}
		\label{fig:far}
	\end{center}
\end{figure}

\begin{figure}[ht]
	\begin{center}
\begin{subfigure}[b]{0.48\textwidth}
\begin{center}
        \includegraphics[width=1\textwidth]{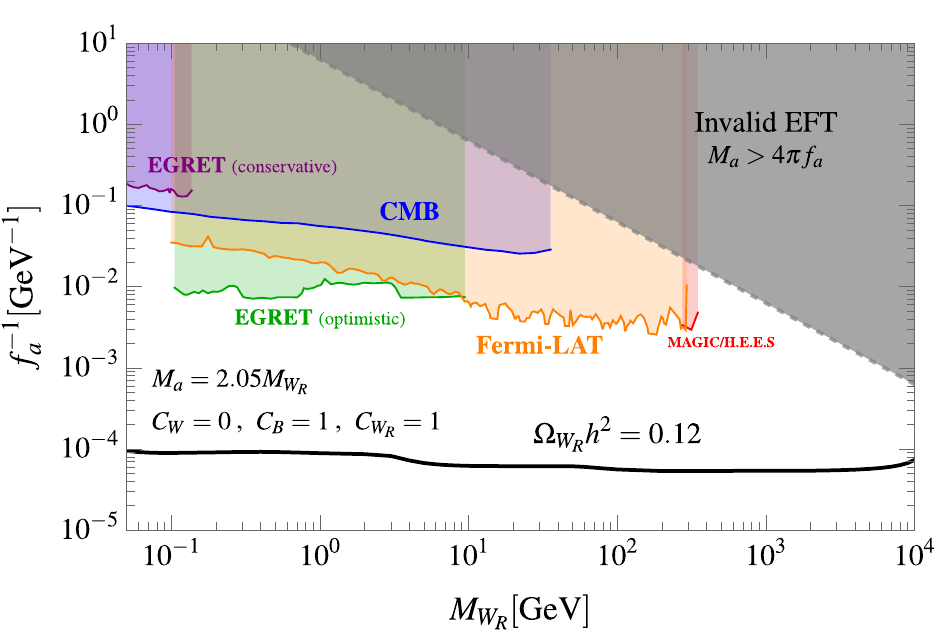}
\end{center}
\end{subfigure}
\hfill
\begin{subfigure}[b]{0.48\textwidth}
\begin{center}
        \includegraphics[width=1\textwidth]{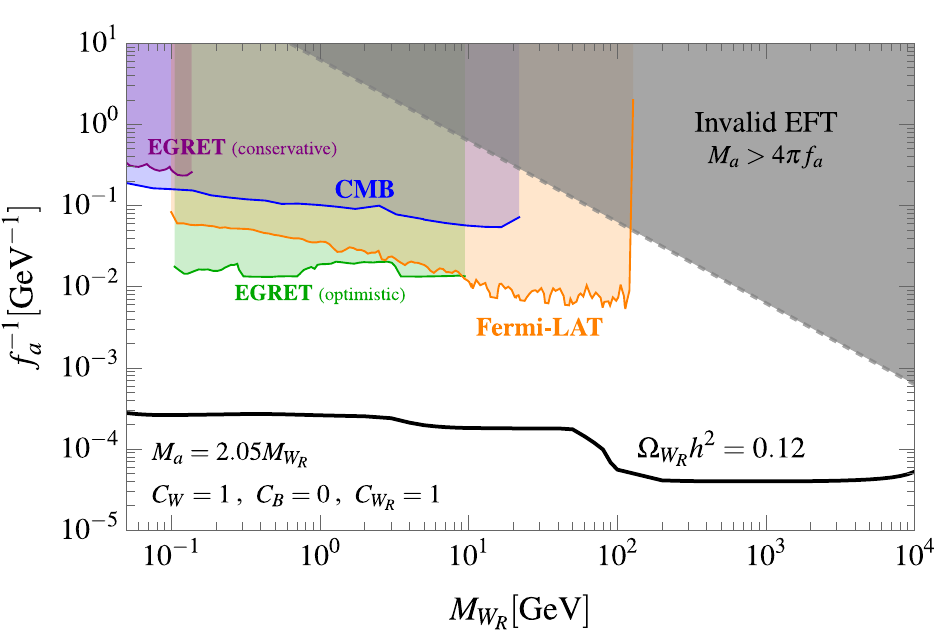}
\end{center}
\end{subfigure}
		\caption{\justifying Indirect detection constraints overlaid onto the $(M_{W_R}, 1/f_a)$ parameter space alongside the observed thermal relic abundance contours ($\Omega h^2 \approx 0.12$) in the near-resonant regime ($M_a = 2.05\,M_{W_R}$), showing the hypercharge-coupled ($B$-dominance, left) and $SU(2)_L$-coupled ($W$-dominance, right) benchmarks. The color coding for the experimental exclusion regions and the EFT breakdown regime is identical to that in Fig.~\ref{fig:far}.}
		\label{fig:res}
	\end{center}
\end{figure}

We utilize the \textbf{micrOMEGAs} package to compute the present-day thermally averaged annihilation cross section $\langle \sigma v \rangle_{\text{ID}}$ at each DM mass $M_{W_R}$ as a function of the effective coupling $1/f_a$. 
At each mass point, we compare the theoretical prediction against the published experimental upper limits $\langle \sigma v \rangle_{\text{exp}}$. Specifically, for a fixed $M_{W_R}$, we perform a numerical scan over $1/f_a$ to locate the boundary where the predicted cross section matches the experimental upper bound, $\langle \sigma v \rangle_{\text{ID}} \approx \langle \sigma v \rangle_{\text{exp}}$. Once the numerical solver converges to within a $1\%$ relative tolerance of the experimental limit, the scan terminates and records the $(M_{W_R}, 1/f_a)$ coordinate along the exclusion boundary. Repeating this procedure across the full DM mass spectrum translates the experimental cross-section limits into upper bounds on the coupling $1/f_a$, as shown in Figs.~\ref{fig:far} and~\ref{fig:res}, where they are overlaid onto the parameter space alongside representative $M_a / M_{W_R}$ thermal relic contours.

Far from resonance, the thermal relic contour remains entirely unconstrained by indirect detection limits across the full $M_{W_R}$ range only for the benchmark scenario with $M_a = M_{W_R}/3$. For the remaining off-resonance benchmarks, the relic contours are excluded by current experimental bounds only within narrow, low-mass intervals. In contrast, for near-resonant benchmarks, the enhanced annihilation rate at freeze-out permits significantly smaller couplings ($1/f_a$), placing the predicted relic curves well outside the current exclusion regions.

Naively, one might expect indirect detection constraints, particularly from monochromatic photon line searches, to severely restrict the parameter space compatible with the observed DM relic abundance. However, our model exhibits the opposite behavior due to the partial-wave hierarchy of the dominant annihilation channels. While DM annihilation into ALP pairs ($W_R W_R \to aa$) proceeds via unsuppressed $s$-wave interactions, direct $s$-channel annihilation through the CP-odd ALP mediator into SM gauge bosons (particularly the diphoton mode $W_R W_R \to \gamma\gamma$) is strictly $p$-wave suppressed ($\langle \sigma v \rangle \propto v^2$). Because the typical DM velocity in galactic halos today ($v \sim 10^{-3}$) is orders of magnitude smaller than at thermal freeze-out ($v \sim 0.3$), the present-day photon line cross section suffers a severe kinematic suppression relative to its early-Universe value. Consequently, current monochromatic line limits are insufficient to rule out the bulk of the viable thermal relic parameter space. Thoroughly probing these remaining regions will therefore require dedicated continuum gamma-ray analyses (targeting cascade topologies such as $W_R W_R \to aa \to 4\gamma$) alongside next-generation, high-sensitivity gamma-ray observatories.

%%%%%%%%%%%%%%% Collider %%%%%%%%%%%%%%%%
\section{Collider Constraints}\label{sec:coll}
%%%%%%%%%%%%%%%%%%%%%%%%%%%%%%%%%%%%%%

ALPs serve as compelling pseudo-Nambu-Goldstone bosons in many beyond the Standard Model (BSM) extensions, frequently acting as viable portals between DM and the SM sector. Having established that our framework successfully reproduces the observed DM relic abundance while evading current indirect detection limits across substantial regions of parameter space, it is essential to examine whether these viable regions can be probed through complementary laboratory searches.

In this section, we evaluate collider and accelerator constraints on the ALP mediator, translating existing experimental upper limits onto the effective coupling $1/f_a$ as a function of the ALP mass $M_a$. Before examining individual experiments, we highlight a crucial kinematic distinction between the visible and invisible decay modes of the ALP. Depending on the mass hierarchy between the ALP and the dark vector triplet, the ALP decays predominantly either into SM gauge bosons (visible decays, for $M_a < 2M_{W_R}$) or directly into DM pairs ($a \to W_R W_R$, invisible decays, for $M_a > 2M_{W_R}$). While invisible decays yield missing transverse energy signatures that substantially weaken standard collider limits, visible decays into SM gauge bosons permit direct invariant-mass reconstruction in narrow-resonance and diphoton searches. Because our thermal relic benchmarks naturally populate broad regions where visible channels remain open and observable, we focus primarily on constraints derived from visible ALP decays.

\begin{figure}
	\begin{center}
\begin{subfigure}[b]{0.48\textwidth}
\begin{center}
        \includegraphics[width=1\textwidth]{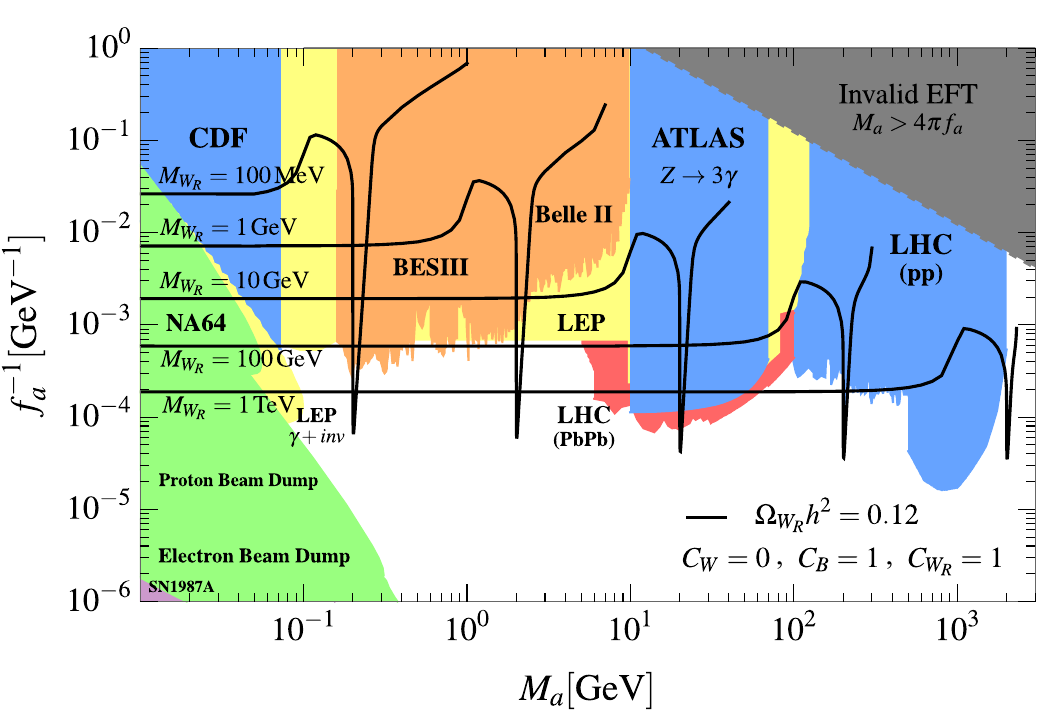}
\end{center}
\end{subfigure}
\hfill
\begin{subfigure}[b]{0.48\textwidth}
\begin{center}
        \includegraphics[width=1\textwidth]{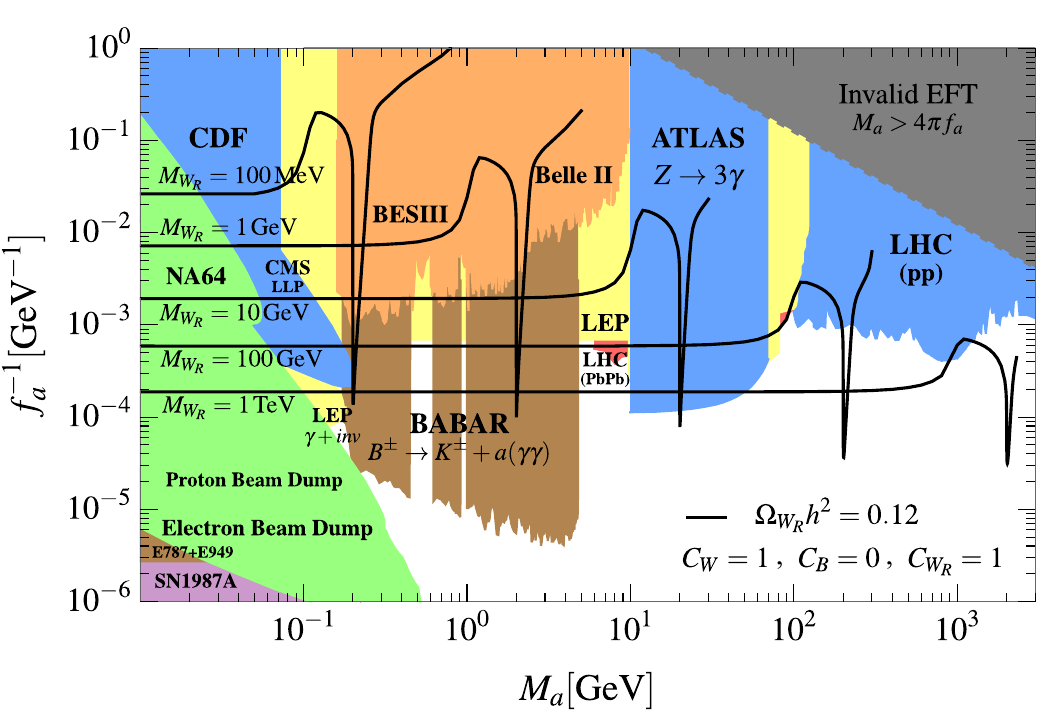}
\end{center}
\end{subfigure}
		\caption{\justifying Collider and astrophysical constraints on the ALP in the $(M_a, 1/f_a)$ plane for the hypercharge-coupled ($B$-dominance, left) and $SU(2)_L$-coupled ($W$-dominance, right) benchmarks, overlaid with the observed thermal relic abundance contours ($\Omega h^2 \approx 0.12$) for several fixed DM masses $M_{W_R}$. The shaded exclusion regions correspond to bounds from hadron colliders (blue), high- and low-energy $e^+e^-$ colliders (yellow and orange), heavy-ion collisions (red), fixed-target and beam-dump experiments (green), and SN observations (SN1987A, purple), while the gray shaded area indicates the regime where the effective field theory (EFT) description breaks down.}
		\label{fig:Coll}
	\end{center}
\end{figure}

Experimental collaborations typically report exclusion limits in the $(M_a, g_{a\gamma\gamma})$ plane assuming a $100\%$ diphoton branching fraction. We recast these limits onto our $(M_a, 1/f_a)$ parameter space by accounting for the benchmark-specific relation between $g_{a\gamma\gamma}$ and $1/f_a$, as well as rescaling by the actual diphoton branching fraction $\text{Br}(a \to \gamma\gamma)$ whenever heavy electroweak ($Z\gamma$, $ZZ$, $W^+W^-$) or invisible ($W_R W_R$) decay channels are kinematically accessible. The resulting exclusion contours, shown in Fig.~\ref{fig:Coll} alongside the thermal relic abundance curves for several fixed DM masses $M_{W_R}$, fall into the following main categories:

%%%%%%%%%%%%%%% Hadron Collider %%%%%%%%%%%%%%%%
\subsection*{Hadron Colliders} 
%%%%%%%%%%%%%%%%%%%%%%%%%%%%%%%%%%%%%%%%%%%%%%

High-energy proton-proton and heavy-ion collisions provide access to a broad spectrum of ALP masses. Standard $pp$ runs probe high mass scales through energetic diphoton resonances, associated production with electroweak gauge bosons, and exotic decays of the Higgs or $Z$ bosons, while heavy-ion collisions ($\text{PbPb}$) exploit intense electromagnetic fields to constrain intermediate masses via clean photon-fusion processes. Combined with forward proton-tagging techniques in exclusive $pp$ scattering, these complementary production channels allow hadron collider experiments to cover a wide range of mass scales and decay signatures~\cite{Jaeckel:2015jla, Bauer:2017ris, Knapen:2016moh, Fichet:2014uka}.

\begin{figure}[t]
  \centering
  \includegraphics[width=0.40\textwidth]{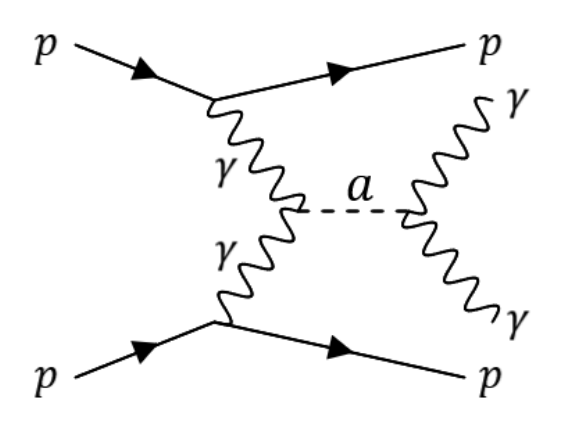}
  \caption{\justifying Feynman diagram for the exclusive production of an ALP ($a$) via photon fusion in proton-proton collisions ($pp \to p \gamma\gamma p$). The incoming protons remain intact in the final state, while the intermediate ALP decays into a pair of photons.}\label{ppcol}
\end{figure}

\paragraph{Light-by-Light Scattering and Diphoton Searches.}
Forward proton-tagging searches in proton-proton collisions by ATLAS~\cite{ATLAS:2023zfc} and CMS/TOTEM~\cite{TOTEM:2023ewz} measure exclusive light-by-light scattering, $pp \to p (\gamma\gamma \to a) p \to p \gamma\gamma p$, to constrain ALPs produced via photon fusion across the $150\text{ GeV}$ to $2\text{ TeV}$ mass range. These measurements rely on a clean, double-tagged signature: the central detectors reconstruct the diphoton pair originating from the ALP decay (see Fig.~\ref{ppcol}), while specialized forward spectrometers tag the surviving intact protons scattered at small angles~\cite{Baldenegro:2018hng}. For broader mass coverage, inclusive diphoton resonance searches in $pp$ collisions constrain both the hypercharge-coupled and $SU(2)_L$-coupled benchmarks. Specifically, strong limits in the lower mass regime are derived from inclusive diphoton analyses~\cite{Biekotter:2025fll, Agrawal:2021dbo}, whereas in the $SU(2)_L$-coupled scenario, where decays into heavy weak gauge bosons dominate above threshold, inclusive diboson searches~\cite{Trzebinski:2025dtr} establish the primary constraints.

\paragraph{Heavy-Ion Collisions.}
At intermediate ALP masses (from roughly $5\text{ GeV}$ to $100\text{ GeV}$), heavy-ion runs ($\text{PbPb}$) at the LHC offer an exceptionally clean environment for ALP searches. The large atomic charge of lead ions generates intense coherent electromagnetic fields, enabling exclusive photon-fusion production ($\gamma\gamma \to a \to \gamma\gamma$) with minimal hadronic activity. Limits established by ATLAS~\cite{ATLAS:2020hii} and CMS~\cite{CMS:2018erd} in these ultra-peripheral collisions effectively bridge the gap between low-energy intensity-frontier experiments and standard high-mass proton-proton searches.

\paragraph{Electroweak Boson Decays.}
High-precision datasets from $Z$-boson production offer a clean window into sub-weak-scale ALPs through exotic radiative decays, in which an on-shell $Z$ boson transitions into a photon and an ALP ($Z \to \gamma a$), followed by $a \to \gamma\gamma$~\cite{Bauer:2017ris}. Because this process proceeds via a resonant, on-shell weak gauge boson, it provides substantially enhanced sensitivity to ALP couplings compared to non-resonant continuum production. Experimentally, the resulting three-photon final state is probed through two complementary detector topologies depending on the ALP boost: as three fully resolved, isolated photons in ATLAS $Z \to \gamma\gamma\gamma$ searches covering ALP masses from roughly $10\text{ GeV}$ up to the $Z$-boson mass threshold ($M_a < M_Z$), or as two merged, highly collimated photons reconstructed as a single electromagnetic cluster in CDF $Z \to \gamma\gamma$ analyses, which probe light ALPs with masses below a few tens of MeV~\cite{Bauer:2017ris}.

\paragraph{Long-Lived Particle Searches.}
Searches focusing on long-lived particles (LLPs) extend sensitivity to weakly coupled ALPs through non-prompt decay signatures that occur far from the primary interaction point. Conventional tracking strategies face severe background limitations for sub-GeV LLPs; however, recasting recent analyses from the CMS endcap muon system, utilizing its steel and chamber layers as a dense sampling calorimeter, allows for the detection of energetic displaced showers~\cite{Mitridate:2023tbj}. This methodology tracks total energy deposition rather than relying on standard invariant mass reconstruction, providing robust sensitivity to light $SU(2)_L$-coupled and photophilic ALPs ($M_a \lesssim 200\text{ MeV}$) in parameter regions previously unprobed by conventional prompt resonance searches.

%%%%%%%%%%%%%%% $e^+e^-$ Collider %%%%%%%%%%%%%%%%
\subsection*{$e^+e^-$ Colliders}
%%%%%%%%%%%%%%%%%%%%%%%%%%%%%%%%%%%%%%%%%%%%%%

Electron-positron ($e^+e^-$) colliders provide exceptionally clean environments for probing ALPs across a wide mass range, utilizing high-energy resonance runs alongside high-luminosity, low-energy datasets.

\setcounter{paragraph}{0}
\paragraph{Large Electron-Positron Collider (LEP).}
Operating primarily at the $Z$ pole alongside higher-energy runs, LEP established foundational exclusion limits on electroweak ALP couplings through two distinct operating regimes:
\begin{itemize}
  \item \textbf{Prompt multi-photon final states:} Stringent constraints across the mass range from roughly $0.01\text{ GeV}$ to $100\text{ GeV}$ are derived from exotic $Z$-boson decays ($Z \to \gamma a$). Depending on the ALP boost and mass, these analyses target either resolved triphoton signals ($Z \to 3\gamma$) or merged, collimated diphoton configurations ($Z \to 2\gamma$)~\cite{Jaeckel:2015jla}.
  \item \textbf{Long-lived or invisible signatures:} In parameter regimes where the ALP proper decay length becomes macroscopic, allowing the particle to traverse the active detector volume before decaying, bounds are extracted from mono-photon searches yielding a single energetic photon accompanied by missing energy ($Z \to \gamma + \text{missing energy}$)~\cite{Mitridate:2023tbj, Dolan:2017osp}.
\end{itemize}

\begin{figure}[t]
  \centering
  \includegraphics[width=0.40\textwidth]{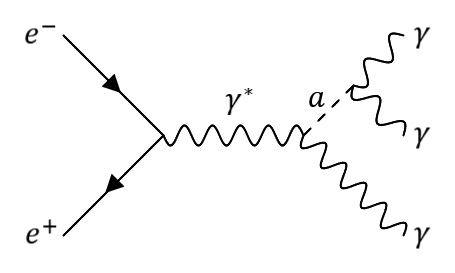}
  \caption{\justifying Feynman diagram for associated ALP production ($e^+e^- \to \gamma a$) via an $s$-channel virtual photon ($\gamma^*$), followed by the subsequent decay of the ALP into a photon pair ($a \to \gamma\gamma$), yielding a triphoton final state ($3\gamma$). This figure is adopted from~\cite{Dolan:2017osp}.}\label{eecol}
\end{figure}

\paragraph{Low-Energy Electron-Positron Colliders.}
For lighter ALP mass domains, dedicated low-energy $e^+e^-$ colliders provide complementary and stringent constraints:
\begin{itemize}
  \item \textbf{Belle II (Associated Production):} Belle II probes the ALP parameter space via associated production channels (see Fig.~\ref{eecol}), specifically through the ALP-strahlung process where an electron-positron pair produces a photon and an ALP ($e^+e^- \to \gamma a$), with the ALP subsequently decaying into a diphoton pair ($a \to \gamma\gamma$). Utilizing its high integrated luminosity and advanced electromagnetic calorimetry, Belle II covers a broad mass range spanning from $0.2\text{ GeV}$ to $9.7\text{ GeV}$~\cite{Belle-II:2020jti}.
  \item \textbf{BESIII (Radiative Decays):} BESIII explores light pseudoscalars through precise measurements of radiative vector meson transitions, focusing on rare $J/\psi$ resonance decays such as $J/\psi \to \gamma a$ followed by $a \to \gamma\gamma$. Operating on massive integrated datasets of $J/\psi$ events, BESIII establishes stringent constraints across mass ranges extending from low energies up to the $J/\psi$ mass threshold ($\approx 3.1\text{ GeV}$)~\cite{BESIII:2024hdv, BESIII:2022rzz}.
\end{itemize}

%%%%%%%%%%%%%%% Fixed Target and Beam Dumps %%%%%%%%%%%%%%%%
\subsection*{Fixed Target and Beam Dumps}
%%%%%%%%%%%%%%%%%%%%%%%%%%%%%%%%%%%%%%%%%%%%%%%%%%%%%%%%%%

Fixed-target and beam-dump facilities provide exceptionally sensitive probes for light, weakly coupled ALPs in the sub-GeV mass domain. In these experimental configurations, high-intensity beams of protons or electrons strike dense, thick targets, producing large fluxes of rare particles via meson decays and bremsstrahlung. Due to their extended lifetimes and suppressed couplings, long-lived ALPs can penetrate heavy shielding blocks or the body of the dump without interacting, subsequently decaying into observable final states (such as diphotons) within a downstream detector volume, or revealing themselves through missing energy signatures~\cite{Beacham:2019nyx, Agrawal:2021dbo, Dobrich:2015jyk, Bjorken:1988as}.

\setcounter{paragraph}{0}
\paragraph{Proton Beam Dump (NuCal).}
Proton beam-dump experiments generate light ALPs primarily through proton-nucleus interactions within dense target material. The NuCal experiment~\cite{Jerhot:2022chi} at the U-70 accelerator used a $70\text{ GeV}$ proton beam impinging on an iron target, coupled with a $23\text{-meter}$ decay volume located $64\text{ meters}$ downstream behind heavy shielding. NuCal establishes stringent constraints on sub-GeV ALPs in the mass range of approximately $10\text{ MeV} \lesssim M_a \lesssim 100\text{ MeV}$~\cite{Dobrich:2015jyk}.

\paragraph{Electron Beam Dump (E137 at SLAC).}
Electron beam-dump searches utilize high-energy electron beams striking heavy metal targets to produce ALPs via electromagnetic processes, predominantly electron-induced bremsstrahlung ($e^- + N \to e^- + N + a$) and Primakoff scattering ($\gamma + N \to a + N$). The E137 experiment at SLAC directed a high-intensity $20\text{ GeV}$ electron beam onto a water-cooled aluminum target, featuring an extensive $179\text{-meter}$ baseline of earth shielding separating the dump from a downstream $204\text{-meter}$ decay volume and electromagnetic calorimeter~\cite{Bjorken:1988as}. E137 constrains light ALPs with masses below the GeV scale~\cite{Dolan:2017osp}.

\paragraph{Electron Fixed Target (NA64).}
Active electron fixed-target experiments, such as NA64~\cite{NA64:2020qwq} at the CERN SPS, deploy a high-energy $100\text{ GeV}$ electron beam onto an active lead-scintillator electromagnetic calorimeter (ECAL) target. NA64 probes ALPs primarily in the mass range of $10\text{ MeV} \lesssim M_a \lesssim 100\text{ MeV}$ via the Primakoff photoproduction process ($\gamma N \to a N$) inside the ECAL dump. The setup utilizes two complementary detection topologies: a visible decay signature, where the ALP decays into diphotons ($a \to \gamma\gamma$) inside downstream hadronic calorimeter modules (HCAL2/HCAL3), and an invisible signature, characterized by a large missing energy deficit in the target ECAL ($E_{\text{ECAL}} \ll E_{\text{beam}}$) when an escaping ALP exits the setup undetected.

%%%%%%%%%%%%%%% Flavor Experiments %%%%%%%%%%%%%%%%
\subsection*{Flavor Experiments}
%%%%%%%%%%%%%%%%%%%%%%%%%%%%%%%%%%%%%%%%%%%%%%%%%%%%%%%%%%

Rare meson decays and flavor-changing neutral currents (FCNC) provide exceptionally sensitive probes for ALPs through loop-induced couplings or flavor-violating interactions~\cite{Izaguirre:2016dfi}. Because flavor constraints depend heavily on the underlying ultraviolet completion, these bounds are often benchmark-dependent and apply specifically to scenarios such as the $SU(2)_L$-coupled framework.

\begin{figure}[t]
  \centering
  \begin{subfigure}[b]{0.48\textwidth}
    \centering
    \includegraphics[width=1\textwidth]{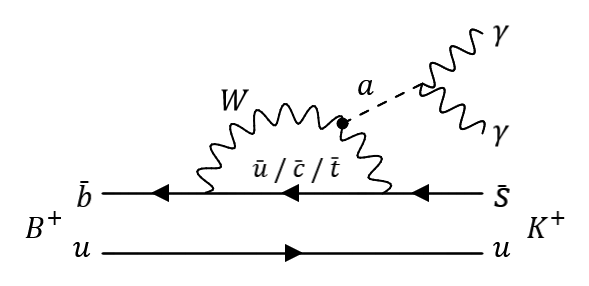}
    \caption*{$B^+ \to K^+ a$}
  \end{subfigure}
  \hfill
  \begin{subfigure}[b]{0.48\textwidth}
    \centering
    \includegraphics[width=1\textwidth]{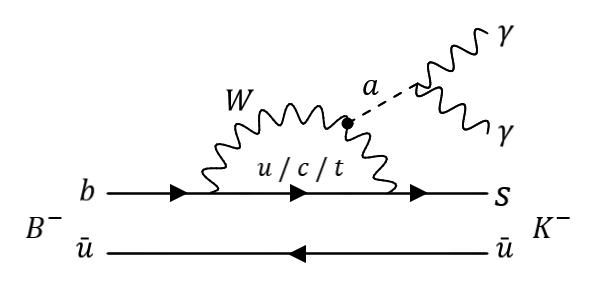}
    \caption*{$B^- \to K^- a$}
  \end{subfigure}
  \caption{\justifying Feynman diagrams for flavor-changing neutral-current decays of charged $B$ mesons ($B^\pm \to K^\pm a$), where the ALP ($a$) subsequently decays into a pair of photons ($a \to \gamma\gamma$).}
  \label{FCNC}
\end{figure}

\setcounter{paragraph}{0}
\paragraph{BABAR ($B$ Meson Decays).}
The BABAR experiment~\cite{BaBar:2001yhh} operated at the PEP-II asymmetric-energy $e^+e^-$ storage ring at the SLAC National Accelerator Laboratory, colliding $9\text{ GeV}$ electrons and $3.1\text{ GeV}$ positrons at a center-of-mass energy of $\sqrt{s} \approx 10.58\text{ GeV}$ on the $\Upsilon(4S)$ resonance. Utilizing a large solid-angle magnetic spectrometer and a high-resolution CsI(Tl) electromagnetic calorimeter, BABAR investigated rare flavor-changing neutral-current decays such as $B^\pm \to K^\pm a$, followed by the visible diphoton decay $a \to \gamma\gamma$ (see Fig.~\ref{FCNC}). These searches probe ALP masses from the sub-GeV scale up to the kinematic limit of the $B\text{-to-}K$ transition ($M_a \lesssim 4.8\text{ GeV}$), placing powerful restrictions on the parameter space, particularly within the $SU(2)_L$-coupled benchmark scenario~\cite{BaBar:2021ich}.

\paragraph{E787 and E949 (Kaon Decays).}
Precision rare kaon decay experiments E787~\cite{E787:2000mqk, E787:2004ovg} and E949~\cite{BNL-E949:2009dza} at the Brookhaven National Laboratory (BNL) Alternating Gradient Synchrotron (AGS) utilized a dedicated solenoidal detector system to constrain flavor-violating transitions characterized by a charged pion plus missing energy ($K^+ \to \pi^+ + \text{invisible}$). The experimental setup involved an intense stopped $K^+$ beam ($\sim 710\text{ MeV}/c$) interacting within an active target, surrounded by a tracking drift chamber and a highly hermetic lead/scintillator photon veto and electromagnetic calorimeter network~\cite{E949:2007xyy}. These measurements effectively probe the low-mass regime up to the kinematic boundary of the $K\text{-to-}\pi$ transition ($M_a \lesssim 100\text{ MeV}$), providing critical coverage for scenarios where long-lived or invisibly decaying ALPs escape the detector volume without detection~\cite{Ertas:2020xcc}.

%%%%%%%%%%%%%%% Astrophysical Bounds %%%%%%%%%%%%%%%%
\section{Astrophysical Constraints}\label{sec:Astro}
%%%%%%%%%%%%%%%%%%%%%%%%%%%%%%%%%%%%%%

Astrophysical observations provide vital, complementary bounds that probe regions of the ALP parameter space entirely inaccessible to terrestrial laboratories. In particular, cooling arguments derived from the core-collapse SN1987A~\cite{Ertas:2020xcc} place stringent constraints on very weakly coupled, light ALPs, as illustrated by the exclusion region in the global parameter space plot of Fig.~\ref{fig:Coll}. While terrestrial beam-dump experiments are limited by their finite detector thresholds and integrated luminosities, SN1987A acts as an extreme natural laboratory where ALPs can be produced in massive quantities within the dense, hot proto-neutron star core. In the extremely weak coupling regime---forming a narrow parameter sliver just below the reach of terrestrial beam dumps---ALPs escape the core without being trapped, draining stellar energy faster than standard neutrino cooling permits and thereby establishing robust lower exclusion boundaries~\cite{Dolan:2017osp, Jaeckel:2015jla, Ertas:2020xcc}.

\section{Summary and Discussion}\label{sec:summary}
In this paper, we have investigated a framework featuring a non-Abelian $SU(2)_R$ hidden sector that communicates with 
the visible sector via an axion-like particle (ALP) portal. Within this construction, the massive $SU(2)_R$ gauge 
bosons serve as a multi-component, mass-degenerate dark matter (DM) candidate. Interactions between the visible and 
hidden sectors are mediated by the ALP through couplings to both the dark $SU(2)_R$ gauge bosons and 
the Standard Model (SM) electroweak gauge sector.

To systematically explore the phenomenology of this setup, we carried out our analysis across two representative benchmark scenarios: the hypercharge-coupled ($B$-dominance) and $SU(2)_L$-coupled ($W$-dominance) frameworks. Assuming thermal equilibrium between the dark sector, the ALP mediator, and the SM thermal bath in the early universe, we evaluated cosmological DM production via the thermal freeze-out mechanism using \textbf{micrOMEGAs} with all relevant annihilation channels included. We demonstrated that the observed relic abundance can be successfully reproduced across a wide range of mass ratios $M_a / M_{W_R}$ (Fig.~\ref{fig:relic}).

Confronting the viable parameter space with experimental and observational constraints reveals distinct behaviors across different energy scales. Notably, because ALP interactions with SM fermions and nucleons are loop-induced, direct detection bounds are negligible; in particular, the scattering cross section scales as $1/f_a^4$ and is additionally spin-dependent and momentum-suppressed. Similarly, indirect detection limits from gamma-ray and CMB observations (Figs.~\ref{fig:far} and \ref{fig:res}) are generally weak across much of the parameter space: the thermal relic line often sits roughly one to two orders of magnitude below current bounds, with notable tension appearing only near EGRET limits at sub-GeV masses for $M_a \gtrsim 1.5 M_{W_R}$ (particularly in the $W$-dominance benchmark). Near the resonance ($M_a \approx 2 M_{W_R}$), the enhanced annihilation rate at freeze-out allows a much smaller coupling $1/f_a$, so the relic contour sits well below all current indirect detection limits and the model remains completely unconstrained by them.

In contrast, terrestrial collider, beam-dump, flavor, and astrophysical bounds are substantially more restrictive across much of the $(M_a, f_a^{-1})$ plane (Fig.~\ref{fig:Coll}). For light ALPs ($M_a \lesssim 0.1\text{--}1\,\text{GeV}$), constraints from SN1987A, electron and proton beam dumps, NA64, CDF, CMS(LLP), E787/E949, and BESIII exclude large portions of the relic contours, while Belle~II, BABAR (in the $W$-dominance benchmark), LEP, LHC heavy-ion ($\text{PbPb}$), and $Z \to 3\gamma$ searches probe intermediate masses up to $\sim 100\,\text{GeV}$. At higher ALP masses ($M_a \sim 0.2\text{--}2\,\text{TeV}$), LHC $pp$ limits become most constraining in the $B$-dominance benchmark, reaching down to $f_a^{-1} \sim 2 \times 10^{-5}\,\text{GeV}^{-1}$ and excluding heavier relic contours such as $M_{W_R} = 1\,\text{TeV}$ in parts of this range, whereas the $W$-dominance benchmark remains less constrained at TeV-scale $M_a$. Specifically, for $M_{W_R} = 1\,\text{TeV}$, small $M_a$ stays unconstrained in the $B$-dominance benchmark, while large $M_a$ remains largely unconstrained in the $W$-dominance benchmark.

Sharp resonant dips around $M_a \approx 2 M_{W_R}$ lower the required coupling to $f_a^{-1} \sim 10^{-4}\,\text{GeV}^{-1}$ (and even lower for sub-GeV $M_{W_R}$), allowing narrow near-resonant parameter points to evade neighboring exclusions---except where a dip falls inside an active bound, such as the $M_{W_R} = 1\,\text{GeV}$ resonance in the $W$-dominance case where BABAR limits reach down to $\sim 10^{-5}\,\text{GeV}^{-1}$.

Finally, we note that collider limits typically assume $\text{BR}(a \to \text{SM}) = 1$, which tends to overestimate exclusions for $M_a > 2M_{W_R}$ once the invisible decay channel $a \to W_R W_R$ opens up. Properly accounting for this requires rescaling bounds with the visible branching ratio alongside dedicated searches for invisible ALP decays. A broader scan over general, independent values of the coupling coefficients $C_W$, $C_B$, and $C_{W_R}$ presents an interesting avenue for future work.

%%%%%%%%%%%%%%%%%%%%%%%%%%%%%%%%%%%%%%%%%%
\section*{Acknowledgments} \label{sec:ack}                                            
%%%%%%%%%%%%%%%%%%%%%%%%%%%%%%%%%%%%%%%%%%
We are grateful to Brian J. Shuve for kindly providing us with the set of indirect constraint bounds utilized in this work. Additionally, the authors acknowledge the use of Google Gemini for AI-assisted language editing and stylistic refinement of the manuscript. All technical calculations, numerical analyses, and scientific conclusions remain solely the responsibility of the authors. 
	
\appendix	 
%%%%%%%%%%%%%%% Appendix A %%%%%%%%%%%%%%%%
\section{Direct Detection Estimate} \label{sec:AppA}
%%%%%%%%%%%%%%%%%%%%%%%%%%%%%%%%%%%%%%

In direct detection experiments, DM--nucleon scattering is split into spin-dependent (SD) and spin-independent (SI) parts depending on whether the non-relativistic interaction couples to nuclear spin or coherently to nucleons. In our $SU(2)_R$ ALP-portal model, the ALP ($a$) couples at tree level to the dark gauge triplet $W_R^i$ and to SM electroweak gauge bosons rather than directly to quarks or nucleons, so direct detection rates are loop-suppressed and small~\cite{Frandsen:2012db}.

\begin{figure}[t]
  \centering
  \includegraphics[width=0.32\textwidth]{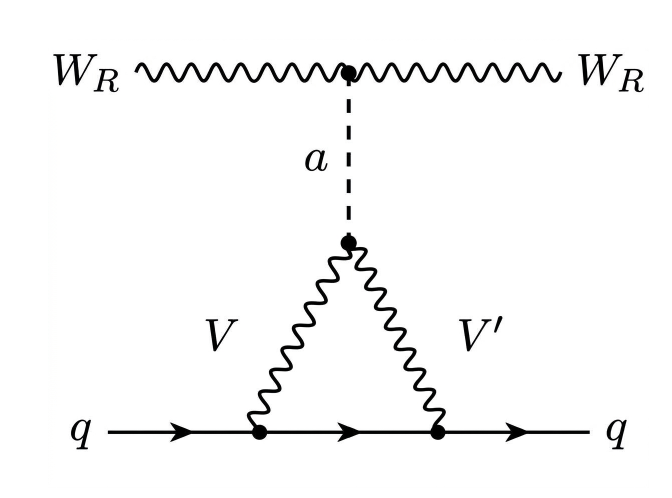}
  \hspace{1cm}
  \includegraphics[width=0.3\textwidth]{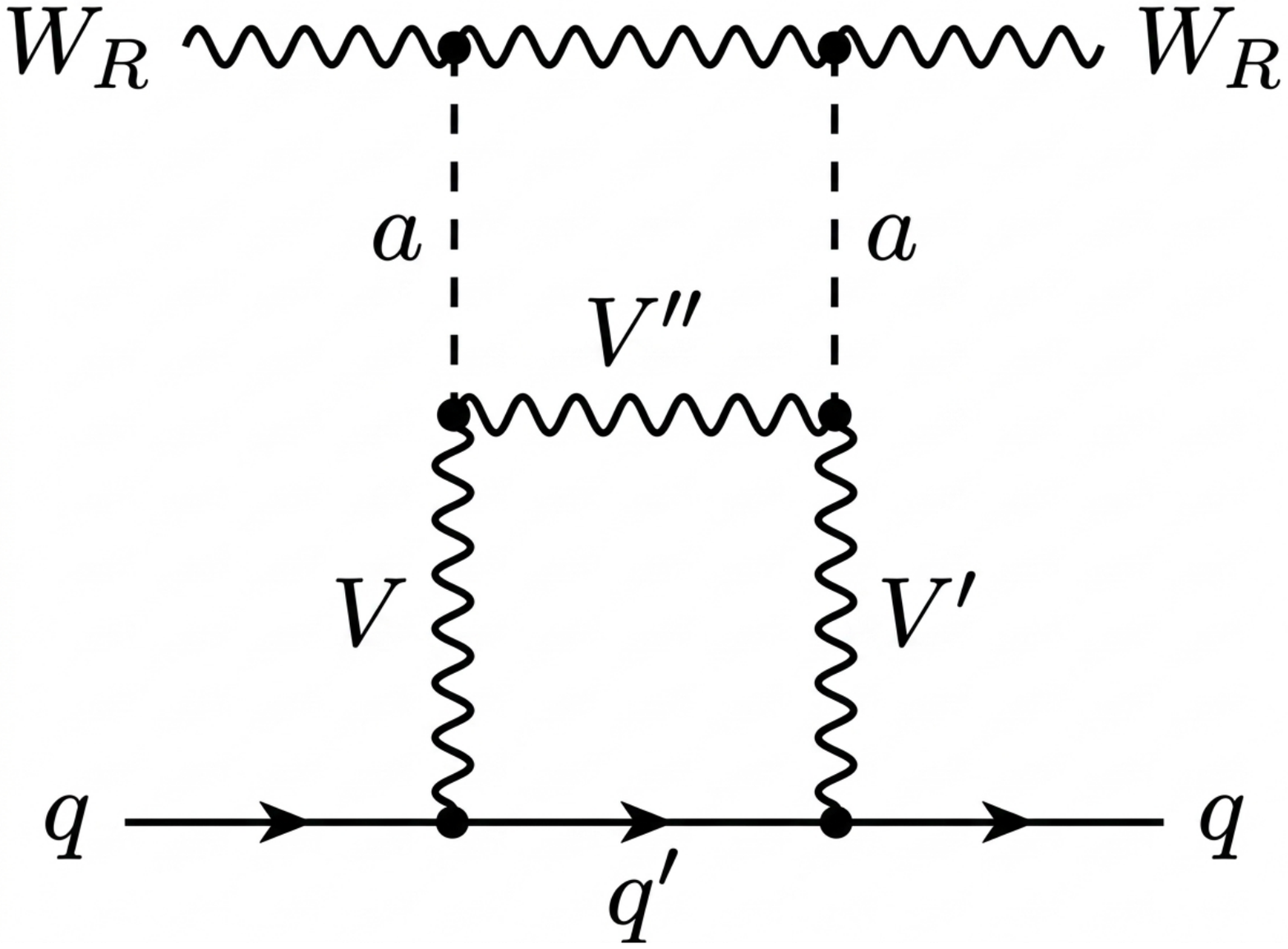}
  \caption{\justifying \textbf{Left:} Single-ALP exchange giving the momentum-suppressed, spin-dependent $\mathcal{O}_6$ interaction ($\sigma_{\text{SD}} \propto q^4/f_a^4$) through a one-loop electroweak gauge-boson triangle ($V, V' \in \{\gamma, Z, W^\pm\}$).
  \textbf{Right:} Double-ALP exchange giving a negligible spin-independent contribution at higher loop order ($\sigma_{\text{SI}} \propto 1/f_a^8$), with $V, V', V'' \in \{\gamma, Z, W^\pm\}$.}
  \label{fig:direct}
\end{figure}

For a single $t$-channel ALP exchange (Fig.~\ref{fig:direct}, left), the ALP reaches nucleons only through a one-loop electroweak gauge-boson triangle, which induces a small pseudoscalar ALP--nucleon coupling proportional to $1/f_a$ and depending only logarithmically on the cutoff~\cite{Bauer:2017ris,Bauer:2021mvw}. Because the ALP is CP-odd, the exchange couples the dark-matter spin to the nucleon spin through the momentum-suppressed operator $\mathcal{O}_6 \propto (\vec{S}_{W_R}\cdot\vec{q})(\vec{S}_N\cdot\vec{q})$, which has no leading velocity suppression~\cite{Fitzpatrick:2012ix,Dent:2015zpa,Gondolo:2020lqva}. The spin-dependent cross section is therefore doubly suppressed: it scales as $1/f_a^4$, because the loop-induced coupling and the dark vertex each carry $1/f_a$, and it carries a further factor $(q/M_a)^4$ from the momentum dependence and the ALP propagator. For a representative relic-allowed $B$-dominance benchmark with $1/f_a \sim 10^{-3}\,\text{GeV}^{-1}$, $M_{W_R} \approx 10\,\text{GeV}$ and $M_a = M_{W_R}/3$, the momentum transfer on a xenon target is at most $q_{\max} \approx 20$--$50\,\text{MeV}$, and the cross section per nucleon is $\lesssim 10^{-51}\,\text{cm}^2$, many orders of magnitude below current limits. Because of the $(q/M_a)^4$ factor the suppression is lost only for $M_a \lesssim q$, a region already excluded by beam-dump and NA64 searches, so direct detection does not constrain the viable parameter space.

Spin-independent scattering from ALP exchange alone enters at higher loop order via double-ALP exchange (Fig.~\ref{fig:direct}, right), giving a spin-even DM bilinear. Because the amplitude scales as $1/f^4_a$, the resulting cross section scales as $\sigma_{\text{SI}} \propto 1 / f_a^8 $ and is negligible across the entire parameter space ($\sigma_{\text{SI}} < 10^{-60}\,\text{cm}^2$).

Overall, because the leading ALP-mediated scattering is loop-induced, momentum-suppressed, and tiny in cross section ($\lesssim 10^{-51}\,\text{cm}^2$), direct detection experiments cannot meaningfully constrain the viable parameter space of our model.

%%%%%%%%%%%%%%% Appendix B %%%%%%%%%%%%%%%%
\section{The Boltzmann Equation and Interaction Rates} \label{sec:AppB}
%%%%%%%%%%%%%%%%%%%%%%%%%%%%%%%%%%%%%%
\numberwithin{equation}{section}
\setcounter{equation}{0}

In cosmological and astrophysical applications, the evolution of the phase-space distribution function $f_i(p, x)$ for a particle species $i$ is governed by the general relativistic Boltzmann equation~\cite{Kolb:1990vq}:
\begin{equation}
\hat{\mathbf{L}}[f_i] = \mathbf{C}[f_i],
\end{equation}
where $\hat{\mathbf{L}}$ is the Liouville operator accounting for spacetime geometry and expansion, and $\mathbf{C}[f_i]$ is the collision operator encoding particle interactions (decays, inverse decays, and scattering processes).

For a homogeneous and isotropic Friedmann-Lema\^itre-Robertson-Walker (FLRW) universe with scale factor $a(t)$ and Hubble parameter $H \equiv \dot{a}/a$, spatial gradients vanish ($\partial_i f = 0$). Using momentum magnitude (or equivalently energy $E$) and cosmic time $t$ as coordinates, the Liouville operator acting on the distribution function $f(E, t)$ takes the explicit form:
\begin{equation}
\hat{\mathbf{L}}[f] = E \left( \frac{\partial f}{\partial t} - H p \frac{\partial f}{\partial p} \right).
\end{equation}
Integrating this equation over momentum space $\frac{d^3p}{(2\pi)^3 E}$ yields the evolution equation for the physical number density $n(t) = g \int \frac{d^3p}{(2\pi)^3} f(E, t)$ (where $g$ is the number of internal degrees of freedom):
\begin{equation}
\dot{n} + 3H n = \int \frac{g d^3p}{(2\pi)^3 E} \mathbf{C}[f],
\end{equation}
where the term $3Hn$ accounts for the dilution of number density due to the expansion of the universe.

For a generic multi-particle reaction $$X + 1 + 2 + 3 + \dots \leftrightarrow i + j + \dots,$$ the collision term contributing to the rate of change of particle $X$'s number density takes the integral form:
\begin{align}
  \int \frac{g d^3p_X}{(2\pi)^3 E_X} \mathbf{C}[f_X] &= -\int \left( \prod_{a \in \text{init}} \frac{d^3p_a}{(2\pi)^3 2E_a} \right) \left( \prod_{b \in \text{final}} \frac{d^3p_b}{(2\pi)^3 2E_b} \right) \notag \\ 
  &\quad \times (2\pi)^4 \delta^{(4)}\left( \sum_{a \in \text{init}} p_a - \sum_{b \in \text{final}} p_b \right) \notag \\ 
  &\quad \times \left[ |\mathcal{M}_{\text{init} \to \text{final}}|^2 \prod_{a \in \text{init}} f_a \prod_{b \in \text{final}} (1 \pm f_b) - |\mathcal{M}_{\text{final} \to \text{init}}|^2 \prod_{b \in \text{final}} f_b \prod_{a \in \text{init}} (1 \pm f_a) \right],
\end{align}
where:
\begin{itemize}
    \item The product $\prod_{a \in \text{init}}$ runs over all incoming particles (including $X, 1, 2, \dots$), and $\prod_{b \in \text{final}}$ runs over all outgoing particles ($i, j, \dots$).
    \item The four-dimensional Dirac delta function, $(2\pi)^4 \delta^{(4)}\left( \sum p_{\text{init}} - \sum p_{\text{final}} \right)$, enforces total four-momentum conservation across the interaction vertex.
    \item Assuming time-reversal invariance, the squared matrix elements for the forward and reverse processes are equal, such that $\vert{}\mathcal{M}_{\text{init} \to \text{final}}\vert{}^2 = \vert{}\mathcal{M}_{\text{final} \to \text{init}}\vert{}^2 \equiv |\mathcal{M}|^2$.
    \item The statistical factors $(1 \pm f)$ account for quantum mechanical Bose-enhancement ($+$) or Pauli-blocking ($-$) effects for identical bosons or fermions, which reduce to standard Maxwell-Boltzmann statistics ($1 \pm f \approx 1$) when particles are dilute.
\end{itemize}

Assuming Maxwell-Boltzmann distributions given by 
\begin{equation}
f_i(E_i) = \frac{n_i}{n_i^{\text{eq}}}\exp\left(-\frac{E_i}{T}\right),
\end{equation}
the collision integral for a $2 \leftrightarrow 2$ scattering process involving particles $X$, $\bar{X}$, $1$, and $2$ (annihilation and inverse annihilation) with a Lorentz-invariant squared matrix element $|\mathcal{M}|^2$ simplifies using the thermally averaged cross section times relative velocity, defined as~\cite{Gondolo:1990dk}:
\begin{align}
  \langle \sigma_{{}_{X\bar{X}\to 1+2}} v \rangle &\equiv \frac{1}{(n_X^{\text{eq}})^2} \int \frac{d^3p_X}{(2\pi)^3 2E_X} \frac{d^3p_{\bar{X}}}{(2\pi)^3 2E_{\bar{X}}} \frac{d^3p_1}{(2\pi)^3 2E_1} \frac{d^3p_2}{(2\pi)^3 2E_2} \notag \\
  &\quad \times (2\pi)^4 \delta^{(4)}(p_X + p_{\bar{X}} - p_1 - p_2 ) |\mathcal{M}|^2 e^{- \frac{E_X + E_{\bar{X}}}{T}} \notag \\
  &\equiv \frac{\int \frac{d^3p_X}{(2\pi)^3} \frac{d^3p_{\bar{X}}}{(2\pi)^3} e^{- \frac{E_X + E_{\bar{X}}}{T}} \, \sigma v_{\text{rel}}}{\int \frac{d^3p_X}{(2\pi)^3} \frac{d^3p_{\bar{X}}}{(2\pi)^3}e^{- \frac{E_X + E_{\bar{X}}}{T}}}, 
\end{align}
where $\sigma$ is the total cross section for the process, $v_{\text{rel}}$ is the relative velocity of the colliding particles, and $n^{\text{eq}}$ denotes the equilibrium number density. In terms of invariant flux, this can be expressed using modified Bessel functions $K_i$ as an integral over the center-of-mass energy squared $s$:
\begin{equation}\label{eq:thermal_sigma_v}
  \langle \sigma_{{}_{X\bar{X}\to 1+2}} v \rangle = \frac{1}{8 M_X^4 T K_2(M_X / T)^2} \int_{4 M_X^2}^{\infty} \sigma_{X\bar{X}} \sqrt{s} \left(s - 4 M_X^2\right) K_1\left(\frac{\sqrt{s}}{T}\right) \, ds.
\end{equation}

Similarly, for decay and inverse decay processes (such as a two-body decay $1 \to 2 + 3$), the thermally averaged decay rate takes the form:
\begin{align}
  \langle \Gamma_{1 \to 2+3} \rangle &\equiv \frac{1}{n_1^{\text{eq}}} \int \frac{d^3p_1}{(2\pi)^3 2E_1} \frac{d^3p_2}{(2\pi)^3 2E_2} \frac{d^3p_3}{(2\pi)^3 2E_3} (2\pi)^4 \delta^{(4)}(p_1 - p_2 - p_3) |\mathcal{M}|^2 e^{- \frac{E_1}{T}} \notag \\
  &= \Gamma_{1 \to 2+3} \frac{K_1(x_i)}{K_2(x_i)},
\end{align}
where $\Gamma_{1 \to 2+3}$ is the partial decay width and $x_i = m_i/T$ is a dimensionless parameter.

From the thermal averages, we define the macroscopic interaction rate $\Gamma$ for particle species $X$ to undergo a scattering or decay process:
$$\Gamma \equiv n_{\text{eq}} \langle \sigma v \rangle.$$
When the interaction rate greatly exceeds the expansion rate of the universe ($\Gamma \gg H$), the particle species remains in thermal equilibrium. Conversely, when the expansion outpaces interactions ($\Gamma \ll H$), the species decouples or freezes out.

To track particle abundances across cosmological epochs without the dilution caused by universe expansion, it is standard practice to define the comoving yield $Y$, normalized to the entropy density $s$:
$$Y_X \equiv \frac{n_X}{s},$$
where $s$ is the total entropy density of the thermal bath, given by:
$$s = \frac{2\pi^2}{45} g_{*S} T^3,$$
with $g_{*S}$ representing the effective degrees of freedom for entropy. Using the dimensionless parameter $x = M_X / T$ as the independent evolution variable instead of cosmic time $t$, the number density evolution equation transforms into the standard master Boltzmann equation for the yield:
\begin{equation}
\frac{dY_X}{dx} = -\frac{s \langle \sigma v \rangle}{x \, H(x)} \left( Y_X^2 - (Y_X^{\text{eq}})^2 \right),
\end{equation}
where $H(x)$ is the Hubble parameter evaluated at temperature $T = M_X/x$, and $Y^{\text{eq}}$ is the equilibrium yield. 

In realistic scenarios such as our model, multiple concurrent processes (such as distinct annihilation channels, decays, or scattering mechanisms) contribute to the depletion or production of particle $X$. Generalizing to include these multiple reaction channels, the master Boltzmann equation for the yield $Y_{W_R}$ (representing the DM candidate in our framework) extends to a sum over all relevant processes:
\begin{align}
  \frac{dY_{W_R}}{dx} &= -\frac{s \langle \sigma_{{}_{W_R W_R \to V V}} v \rangle^{\text{sub}} (Y_{W_R}^{\text{eq}})^2}{x H(x)} \left[ \frac{Y_{W_R}^2}{(Y_{W_R}^{\text{eq}})^2} - 1 \right] \notag \\
  &\quad - \frac{s \langle \sigma_{{}_{W_R W_R \to aa}} v \rangle (Y_{W_R}^{\text{eq}})^2}{x H(x)} \left[ \frac{Y_{W_R}^2}{(Y_{W_R}^{\text{eq}})^2} - 1 \right] \notag \\
  &\quad - \frac{\langle \Gamma_a \rangle Y_a^{\text{eq}}}{x H(x)} \text{Br}(a \to W_R W_R) \left[ \frac{Y_{W_R}^2}{(Y_{W_R}^{\text{eq}})^2} - 1 \right].
\end{align}
With this comprehensive framework established, we can examine each specific process in detail. 
The corresponding squared matrix elements and cross sections are evaluated analytically using the FeynCalc 10.2.0~\cite{Shtabovenko:2025lxq} package in Mathematica, with further details of the calculations provided in the following subsections.

\subsection{$W_R W_R \to aa$}\label{B.1}
In the mass regime $M_a < M_{W_R}$, the dominant DM annihilation channel is into a pair of ALPs, with the cross section given by
\begin{align}\label{124}
  \sigma_{{}_{W_R W_R \to a a}}
  &= \frac{16}{9 \pi s (s - 4 M_{W_R}^2) f_a^{4}} \Bigg[ s \beta_a \beta_{W_R} F(M_a, M_{W_R}, s) \notag\\
  &\quad + \frac{2s\sqrt{1 - \frac{4 M_{a}^2}{s}}\sqrt{1 - \frac{4 M_{W_{R}}^2}{s}}N(M_a, M_{W_R}, s)}{M_a^4 - 4 M_{W_R}^2 M_a^2 + M_{W_R}^2 s} \notag\\
  &\quad + \frac{4}{2 M_a^2 - s} P(M_a, M_{W_R}, s) \ln \left( \frac{s(1 + \beta_a \beta_{W_R}) - 2 M_a^2}{s(1 - \beta_a \beta_{W_R}) - 2 M_a^2} \right) \Bigg],
\end{align}
where the auxiliary functions are defined as
\begin{equation*}
  F(M_a, M_{W_R}, s) = 4 M_a^4 - 4(M_a^2 + M_{W_R}^2)s + 5 s^2,
\end{equation*}
\begin{equation*}
  N(M_a, M_{W_R}, s) = (M_a^2 - 4 M_{W_R}^2)^2 M_a^4 + 2 M_{W_R}^2 (M_a^2 - 4 M_{W_R}^2) s M_a^2 + 2 M_{W_R}^4 s^2,
\end{equation*}
\begin{align*}
  P(M_a, M_{W_R}, s) &= 3 M_a^8 - 4 (2 M_{W_R}^2 + s) M_a^6 + (s^2 - 16 M_{W_R}^4 + 16 s M_{W_R}^2 ) M_a^4 \\
  &\quad + 4 M_{W_R}^2 (4 M_{W_R}^2 - 3 s) s M_a^2 + M_{W_R}^2 s^2 (3 s - 4 M_{W_R}^2),
\end{align*}
\begin{equation*}
  \beta_{W_R} = \sqrt{1 - \frac{4 M_{W_{R}}^2}{s}}, \quad \beta_a = \sqrt{1 - \frac{4 M_{a}^2}{s}}.
\end{equation*}

Evaluating the thermal average yields
\begin{equation}\label{eq:thermal_wr_aa}
  \begin{split}
  \langle \sigma_{{}_{W_R W_R \to aa}} v \rangle &= \frac{128 M_{W_R} (M_{W_R}^2 - M_a^2) \sqrt{1 - \frac{M_a^2}{M_{W_R}^2}}}{9 \pi f_a^4 (M_a^2 - 2 M_{W_R}^2)^4} \notag \\
  &\quad \times \Big( 16 M_{W_R}^7 + 40 M_{W_R}^6 T - 32 M_{W_R}^5 M_a^2 - 28 M_{W_R}^4 M_a^2 T \notag \\
  &\quad\qquad + 20 M_{W_R}^3 M_a^4 + 14 M_{W_R}^2 M_a^4 T - 4 M_{W_R} M_a^6 - 3 M_a^6 T \Big),
  \end{split}
\end{equation}
which, for the benchmark scenario $M_a = M_{W_R}/3$, exhibits the expected parametric scaling $\langle \sigma_{{}_{W_R W_R \to aa}} v \rangle \sim M_{W_R}^2 / f_a^4$.

\subsection{$W_R W_R \to \gamma \gamma$}\label{B.2}
The cross section for DM annihilation into a diphoton final state mediated by an ALP is given by
\begin{equation}\label{120}
  \sigma_{{}_{W_R W_R \to \gamma \gamma}} = \frac{g_{a \gamma\gamma}^2}{18 \pi f_{a}^2} \frac{s^3 \sqrt{1 - \frac{4 M_{W_{R}}^2}{s}}}{(s - M_a^2)^2 + M_{a}^2 \Gamma_a^2}.
\end{equation}
To evaluate the thermally averaged cross section, we substitute this expression into Eq.~\eqref{eq:thermal_sigma_v}:
\begin{align}\label{121}
  \langle \sigma_{{}_{W_R W_R \to \gamma \gamma}} v \rangle &= \frac{g_{a\gamma\gamma}^2}{144 \pi M_{W_{R}}^4 T K_2^2(M_{W_R}/T) f_{a}^2} \int_{4M_{W_R}^2}^{\infty} \frac{s^{9/2} \left( 1 - \frac{4M_{W_R}^2}{s} \right)^{3/2}}{(s - M_a^2)^2 + M_{a}^2 \Gamma_a^2} K_1\left(\frac{\sqrt{s}}{T}\right) ds \notag \\
  &\simeq \frac{32 g_{a\gamma\gamma}^2}{3 \pi f_{a}^2} \frac{M_{W_{R}}^6}{(4 M_{W_{R}}^2 - M_{a}^2)^2 + M_{a}^2 \Gamma_a^2} \frac{T}{M_{W_{R}}},
\end{align}
where we have expanded the thermally averaged cross section up to the leading velocity-squared term, $v^2 \sim T/M_{W_R}$.

Near and above the resonance threshold, the ALP can decay into both $W_R$ pairs and standard model diphotons. Within the narrow-width approximation, where the ALP propagator is replaced by a Dirac delta function, the thermally averaged cross section integral simplifies to
\begin{equation}\label{122}
  \langle \sigma_{{}_{W_R W_R \to \gamma \gamma}} v \rangle = \frac{g_{a\gamma\gamma}^2}{144 M_{W_{R}}^4 T K_2^2(M_{W_R}/T) f_{a}^2} \frac{M_{a}^8}{\Gamma_a} \left( 1 - \frac{4M_{W_R}^2}{M_a^2} \right)^{3/2} K_1\left(\frac{M_a}{T}\right).
\end{equation}
Depending on whether the ALP decays predominantly into DM or SM states, we can substitute the corresponding ALP decay widths into Eq.~\eqref{122}. For instance, in the regime where ALP decays to $W_R$ pairs dominate, we can utilize the partial width expressions to obtain
\begin{equation}\label{123}
  \langle \sigma_{{}_{W_R W_R \to \gamma \gamma}} v \rangle = \frac{\pi g_{a\gamma\gamma}^2 M_a^5 K_1\left(\frac{M_a}{T}\right)}{432 M_{W_{R}}^4 T K_2^2(M_{W_R}/T)}.
\end{equation}
For $M_a \approx 2 M_{W_R}$ and $x \equiv M_{W_R}/T \sim 20$ during freeze-out, the thermally averaged cross section scales as $\langle \sigma_{{}_{W_R W_R \to \gamma \gamma}} v \rangle \sim g_{a\gamma\gamma}^2 \sim 1/f_a^2$. Consequently, to maintain the correct thermal relic abundance, $1/f_a$ remains approximately constant in this regime.

Note that the above expansion breaks down very close to the resonance pole. Specifically, when ALP decay to DM dominates, its partial width vanishes identically at the threshold $M_a = 2 M_{W_R}$, while in regimes where diphoton decays dominate, the naive thermally averaged cross section vanishes exactly on resonance. Therefore, exact numerical evaluation of the thermal integral is required in the immediate vicinity of the pole.

\subsection{ALP Decay Widths}
The partial decay widths of the ALP into pairs of gauge bosons, including both the dark sector $SU(2)_R$ states and SM electroweak gauge bosons, are given by the following expressions:

\begin{align}
  \Gamma_{a \to W^{+}_{R}W^{-}_{R}} &= \frac{g_{aW_{R}W_{R}}^2 M_{a}^3 \left(1 - \frac{4 M_{W_R}^2}{M_a^2}\right)^{3/2}}{32 \pi}, \label{230} \\[6pt]
  \Gamma_{a \to W^{3}_{R}W^{3}_{R}} &= \frac{g_{aW_{R}W_{R}}^2 M_{a}^3 \left(1 - \frac{4 M_{W_R}^2}{M_a^2}\right)^{3/2}}{64 \pi}, \label{240} \\[6pt]
  \Gamma_{a \to W^{+}W^{-}} &= \frac{g_{aWW}^2 M_{a}^3 \left(1 - \frac{4 M_{W}^2}{M_a^2}\right)^{3/2}}{32 \pi}, \label{250} \\[6pt]
  \Gamma_{a \to ZZ} &= \frac{g_{aZZ}^2 M_{a}^3 \left(1 - \frac{4 M_{Z}^2}{M_a^2}\right)^{3/2}}{64 \pi} \label{260} \\[6pt]
  \Gamma_{a \to \gamma Z} &= \frac{g_{a\gamma Z}^2 M_{a}^3 \left(1 - \frac{M_{Z}^2}{M_a^2}\right)^{3}}{32 \pi}, \label{270} \\[6pt]
  \Gamma_{a \to \gamma \gamma} &= \frac{g_{a\gamma \gamma}^2 M_a^3}{64 \pi}, \label{280}
\end{align}
where the factors of $1/64\pi$ versus $1/32\pi$ incorporate the identical-particle phase-space symmetry factors ($1/2!$) for $W_R^3 W_R^3$, $ZZ$, and $\gamma\gamma$ final states.

	%%%%%%%%%%%%%%%%%%%%%%%%%%%%%%%%%%%%%%%%%%
	\bibliographystyle{JHEP}                                                                                      
	%%%%%%%%%%%%%%%%%%%%%%%%%%%%%%%%%%%%%%%%%%%
	\bibliography{Dark}

\end{document}